\documentclass[aps,prl,reprint,superscriptaddress]{revtex4-2}
\usepackage{bm} \usepackage{graphicx} \usepackage{amsmath,amsthm,stmaryrd,amssymb}
\usepackage{color}
\usepackage{hyperref}

\DeclareMathOperator*{\Tr}{Tr}
\DeclareMathOperator*{\ave}{\mathbb E}

\DeclareMathOperator{\Cov}{Cov}
\DeclareMathOperator{\Var}{Var}
\newcommand{\ket}[1]{\vert{#1}\rangle}

\newcommand{\bra}[1]{\langle{#1}\vert}

\newcommand{\bs}[1]{\boldsymbol{#1}}

\def\mmd{MMD$^2$~}
\def\mmdm{\mathrm{MMD}^2}
\def\mmdemp{\overline{\mathrm{MMD}}^2}

\definecolor{LB}{RGB}{134,41,198}%fiorentina color

\newtheorem{lemma}{Lemma}[section]
\newtheorem{thm}{Theorem}[section]

\newcommand{\TV}{\mathrm{TV}}
\newcommand{\dist}{\mathrm{dist}}
\newcommand{\tang}{\mathcal T}
\newcommand{\qfi}{\mathcal I}
\newcommand{\figorbox}[3]{\IfFileExists{#2}{\includegraphics[width=#1]{#2}}{%
  \fbox{\parbox[c][0.24\textwidth][c]{\dimexpr#1-2\fboxsep-2\fboxrule\relax}{\centering\ttfamily #3}}}}

\begin{document}

\title{Learning Gaussian boson sampling experiments from their samples}

\author{Leonardo Banchi} \email{leonardo.banchi@unifi.it}
\affiliation{Department of Physics and Astronomy, University of Florence,
via G. Sansone 1, I-50019 Sesto Fiorentino (FI), Italy}
\affiliation{ INFN Sezione di Firenze, via G. Sansone 1, I-50019, Sesto Fiorentino (FI), Italy }

\author{Ulrik L. Andersen}
\email{ulrik.andersen@fysik.dtu.dk}
\affiliation{Center for Macroscopic Quantum States (bigQ), Department of Physics, Technical University of Denmark,
Fysikvej, 2800 Kongens Lyngby, Denmark}

\begin{abstract}
Gaussian boson sampling (GBS) distributions are hard to compute and, at low loss, are believed to be hard to sample from classically, which makes it difficult to assess what an experiment has actually implemented. We show that the underlying Gaussian state can be learnt classically from the samples: the maximum mean discrepancy has a closed form for any covariance matrix, is trainable for any number of modes and photons, and bounds the errors on a broad class of expectation values. For Borealis data with up to 288 modes, the learnt states match the samples over ten times better than the calibrated model, in most cases close to the shot-noise limit. GBS is thus hard to sample from yet easy to train. Our results offer a scalable way to characterize and validate GBS devices directly from their samples.
\end{abstract}

\maketitle

\emph{Introduction.---}%
Gaussian boson sampling (GBS) \cite{hamilton2017gaussian,kruse2019detailed} is a model of photonic quantum computation
where a multimode Gaussian state, obtained by sending squeezed light through a linear interferometer,
is measured with photon-number-resolving (PNR) detectors.
The probability of each outcome is proportional to the hafnian of a matrix built from the covariance matrix of the state,
which is $\sharp$-P hard to compute, and for low losses even approximate sampling is believed to be intractable for classical computers
\cite{aaronson2013computational,hamilton2017gaussian,deshpande2022quantum}.
GBS has thus become one of the main platforms for demonstrating a quantum computational advantage \cite{zhong2020quantum,madsen2022quantum},
with proposed applications that range from graph and molecular problems to machine learning \cite{bromley2020applications,banchi2020molecular}.

The same hardness makes it difficult to establish what a given experiment has actually implemented.
Experiments are validated against a ground-truth model, whose covariance matrix is reconstructed from independent calibrations
of sources, interferometer and losses, by comparing low-order correlation functions \cite{phillips2019benchmarking}
or the likelihood of those samples for which probabilities can be computed \cite{zhong2020quantum,madsen2022quantum}.
However, calibrations are imperfect, classical models may explain the data better than the calibrated ground truth \cite{martinez2023classical},
and the classical algorithms that challenge these experiments exploit their imperfections, most notably photon losses \cite{qi2020regimes,oh2024classical}.
It is then natural to ask whether the Gaussian state can be learnt directly from the measured samples, namely
whether we can find a Gaussian state whose photon-number statistics most closely match those of the experiment.

This learning problem is hard for standard tools. Likelihood-based methods are precluded at scale by the cost of computing hafnians,
the gradients of typical cost functions can be estimated only for restricted parametrizations and by repeatedly sampling from the device being trained \cite{banchi2020training},
while matching selected low-order photon-number moments \cite{phillips2019benchmarking,cardin2024photon} constrains only the chosen ones.
A way forward comes from the analogy with instantaneous quantum polynomial (IQP) circuits \cite{shepherd2009temporally,bremner2011classical}, 
which are difficult to sample from and yet easy to train: with the maximum mean discrepancy (MMD) \cite{gretton2012kernel} as cost function, 
training only involves expectation values that a classical computer can estimate without sampling from the circuit \cite{rudolph2024trainability,recio2025train}. 
This was later exploited in photonic setups \cite{gottlieb2026efficient,kolarovszki2026generative,kurkin2026universality} 
in a restrictive setting, without using the full Fock measurements.

Here we show that GBS with PNR detectors enjoys the same property, and we use it to learn GBS experiments from their samples. 
The reason is that, for kernels that only depend on the difference between two photon-number patterns, the MMD compares the distributions 
through their Fourier transforms, namely their characteristic functions, and for Gaussian states the photon-number characteristic function 
follows from the determinant of a matrix of the same dimensions as the covariance matrix. 
The cost function and its gradient are then computed in polynomial time, without truncating the Fock space and for any amount of loss, 
while the experiment only enters through the empirical characteristic function of its samples. 
We also remove the bias that shot noise introduces in the cost function, we show how to choose the kernel from the data in such a way that the characteristic function does not concentrate, 
and we bound the errors due to the finite number of samples and of random frequencies. 
Finally, we show that a small cost guarantees accurate photon-number correlators, evaluated within a Gaussian window, and that for Gaussian states it locally bounds the total variation distance. 
A generative model trained in this way still needs a quantum device to produce new samples. 
Here the data themselves come from a GBS device: the learnt state is a description of the experiment inferred from its own samples, 
which can be used to certify it, e.g.~against its calibrated ground truth, and to reproduce it with a different device, namely to generate new samples with the same statistics. 
We apply the method to the data of the Borealis experiment \cite{madsen2022quantum} with up to 288 modes, 
where the learnt states lower the cost by more than two orders of magnitude with respect to the calibrated model.

\emph{Problem definition.---}%
We consider the problem of training a GBS device to reproduce the statistics of another GBS device.
Let $\rho$ and $\sigma$ be their  Gaussian states: $\sigma$ is the unknown state and $\rho$ is the trainable state.
Their GBS distributions
\begin{align}
  p(\bs n) &= \bra{\bs n}\rho\ket{\bs n},  &
  q(\bs n) &= \bra{\bs n}\sigma\ket{\bs n},
  \label{eq:gbs}
\end{align}
are $\sharp$-P hard to evaluate classically and, for low losses, sampling from them is thought to require a quantum device. Accordingly, $p(\bs n)$ is the trainable
GBS distribution while $q(\bs n)$ is the ``true'' distribution to be learnt.
We can define a distance between distributions via the \mmd cost function \cite{gretton2012kernel,micchelli2006universal},
which is defined as
  $\mmdm(p,q) = \| \mu_p - \mu_q \|^2$ where the norm is evaluated in the reproducing kernel Hilbert space and
  $\mu_p = \ave_{\bs n\sim p} [\phi(\bs n)]$, where $\phi$ is a feature map. Having defined a kernel $K(\bs n,\bs m) =
  \langle \phi(\bs n),\phi(\bs m)\rangle$, and its average 
  $\mathcal K(p,q) = \ave_{\bs n\sim p, \bs m\sim q} K(\bs n, \bs m)$, then the \mmd can be expressed as 
  $\mmdm(p,q) = \mathcal K(p,p)+\mathcal K(q,q)-2\Re\mathcal K(p,q)$. 
%the \mmd can be expressed as
%\begin{align}
%  \mmdm(p,q) ={}& \ave_{\bs n\sim p, \bs m\sim p} K(\bs n, \bs m) + \ave_{\bs n\sim q, \bs m\sim q} K(\bs n, \bs m)
%      \nonumber \\ & - 2\ave_{\bs n\sim p, \bs m\sim q} K(\bs n, \bs m).
%        \label{eq:mmd kernel}
%\end{align}
For certain choices of kernels $K$, called \textit{characteristic} or \textit{universal} \cite{micchelli2006universal},
$\mmdm(p,q)=0$ if and only if $p=q$.

We restrict ourselves to  kernels satisfying $K(\bs n,\bs m)= K(\bs n-\bs m)$
and normalized such that $K(\bs 0)=1$. Then, according to Bochner's theorem
\cite{rahimi2007random}, $K(\bs n-\bs m) = \int d\bs \omega\, e^{i\bs \omega \cdot (\bs n-\bs m)} P(\bs \omega),
%  \label{eq:bochner}
$ where $P(\bs \omega)$ is a probability distribution. %Plugging such expansion in Eq.~\eqref{eq:mmd kernel} 
Using such an expansion
it is simple to show that the
\mmd can be written as
\begin{equation}
  \mmdm(\rho,\sigma) = \int d\bs \omega\, P(\bs \omega) \left| \chi_\rho(\bs \omega) - \chi_\sigma(\bs \omega)\right|^2,
  \label{eq:mmd chi}
\end{equation}
where $\chi_\rho$ is the photon-number characteristic function
\begin{equation}
  \chi_\rho(\bs \omega) = \langle e^{i\bs\omega\cdot\hat{\bs n}}\rangle_\rho,
  \label{eq:chi}
\end{equation}
which is different from the standard characteristic function of Gaussian states.
Eq.~\eqref{eq:mmd chi} expresses the \mmd in terms of expectation values, as in \cite{rudolph2024trainability}.

Our first result is that, for Gaussian states, these expectation values have a simple closed form.
The function \eqref{eq:chi} is related to the photon-number generating function \cite{cardin2024photon} and, as derived in
Appendix~\ref{app:Photon Number Characteristic Function}, for a Gaussian state with no displacement
\begin{equation}
  \chi_\rho(\bs \omega)  = \frac1{\sqrt{\det[\openone+(\openone-W)(V_\rho-\openone/2)]}},
  \label{eq:chi gaussian}
\end{equation}
where $V_\rho$ is the state's covariance matrix, normalized such that $V_\rho=\openone/2$ for the vacuum state,
and $W$ is a diagonal matrix with entries $e^{i \omega_j}$, repeated for the two quadratures of each mode.
A displacement multiplies Eq.~\eqref{eq:chi gaussian} by the exponential of a quadratic form in the first moments, Eq.~\eqref{eq:chi gaussian mu}.
Care is needed with the sign of the square root, which is fixed by continuity in $\bs\omega$ starting from $\chi_\rho(\bs 0)=1$ and in general differs from the principal value: 
a stable way to evaluate it is given in Lemma~\ref{lemma:branch}.
For instance, for a single-mode thermal state with $\bar n$ photons on average, $V_\rho=(\bar n+\frac12)\openone$ and
Eq.~\eqref{eq:chi gaussian} gives $\chi_\rho(\omega)=[1+\bar n(1-e^{i\omega})]^{-1}$, the characteristic function of the Bose-Einstein distribution.

Therefore, the characteristic function is easy to compute both classically, via Eq.~\eqref{eq:chi gaussian}, 
and from the experimental samples of a GBS device.
For $M$ modes the former requires $\mathcal O(M^3)$ operations, without any truncation of the Fock space and for both pure and mixed states,
so photon losses are exactly taken into account.
Moreover, since $\chi_\rho$ is periodic with period $2\pi$, the integration in Eq.~\eqref{eq:mmd chi} can be
restricted to the $M$-dimensional torus $[-\pi,\pi]^{\times M}$, upon replacing $P$ with its periodization.
Since $\chi_\rho$ is the Fourier series of $p$, it follows that $\mmdm(\rho,\sigma)=0$ if and only if $p=q$ whenever such periodization has full support.

\emph{Learning from samples.---}%
Using the idea behind random Fourier feature models \cite{rahimi2007random}, we 
sample $T$ frequencies ($T$ for training) $\bs \omega_t$ from $P(\bs \omega)$  and
``train'' the model by minimizing the empirical cost function
\begin{equation}
  D_T(\rho,\mathrm{exp}) =
  \frac 1T \sum_{t=1}^T \left| \chi_\rho(\bs \omega_t) - \chi_{\mathrm{exp}}(\bs \omega_t)\right|^2 ,
  \label{eq:cost train}
\end{equation}
where
\begin{align}
  \chi_{\mathrm{exp}}(\bs\omega) &=
  \frac1S\sum_{s=1}^S e^{i\bs\omega\cdot\bs n_s}, &
  \chi_{\sigma} &= \ave_{\mathrm{exp}}[\chi_{\mathrm{exp}}],
  \label{eq:chi exp}
\end{align}
$S$ is the number of measurement shots and $\bs n_{s}$ is the vector of PNR outcomes at shot $s$. The problem with the above empirical cost function is that it introduces a bias, as 
$\ave_{\mathrm{exp}}[|\chi_{\mathrm{exp}}|^2] \neq |\chi_\sigma|^2 $. In order to remove it
we need to replace $|\chi_{\mathrm{exp}}(\bs\omega)|^2$ with % $\ave_{\mathrm{exp}} \left[ \frac1{S(S-1)}\sum_{s\neq s'} e^{i\bs\omega \cdot (\bs n_s - \bs n_{s'})}  \right] = \ave_{\mathrm{exp}} \left\{\frac{S}{S-1} \left[\left|\chi_{\mathrm{exp}}(\bs \omega)\right|^2 - \frac1S\right]\right\}$
$ \frac1{S(S-1)}\sum_{s\neq s'} e^{i\bs\omega \cdot (\bs n_s - \bs n_{s'})}= 
\frac{S}{S-1}\left|\chi_{\mathrm{exp}}(\bs \omega)\right|^2 - \frac1{S-1}$,
and write
\begin{align}
  \mmdemp(\rho,\mathrm{exp}) ={}& D_T(\rho,\mathrm{exp}) 
  %\nonumber \\ & - \frac 1T 
  -\sum_{t=1}^T
   \frac{1-\left|\chi_{\mathrm{exp}}(\bs \omega_t)\right|^2}{T(S-1)}.
  \label{eq:mmd empirical}
\end{align}
The latter satisfies $\ave_{\bs\omega,\mathrm{exp}} 
\mmdemp(\rho,\mathrm{exp}) = \mmdm(\rho,\sigma)$ for any fixed $\rho$. Note though
that the last term is constant with respect to $\rho$ and thus does not
affect training.
It sets, however, the scale against which the outcome of training must be judged.
Indeed, when the model coincides with the target ($\rho=\sigma$) the cost function \eqref{eq:cost train} does not vanish:
its value $\Delta_S^2 = D_T(\sigma,\mathrm{exp})$ has expectation
\begin{equation}
  \ave_{\mathrm{exp}}[\Delta_S^2] = \frac1{TS}\sum_{t=1}^T \left(1-|\chi_\sigma(\bs\omega_t)|^2\right) \leq \frac 1S,
  \label{eq:shot noise level}
\end{equation}
which we call the shot-noise level, and the last term in Eq.~\eqref{eq:mmd empirical} is its unbiased estimate.
A trained cost comparable with the shot-noise level means that, at the chosen frequencies, the model is statistically indistinguishable from the experiment, 
while a larger value signals either that training is incomplete or that no model in the family describes the data.
After training the cost can even decrease below this level, as part of the noise is fitted by the model.
Overall, the experiment only enters through the $T$ complex numbers $\chi_{\mathrm{exp}}(\bs\omega_t)$, which are computed once from the samples,
while each evaluation of the cost function and of its gradient requires $\mathcal O(TM^3)$ operations.
Minimizing Eq.~\eqref{eq:cost train} is an instance of parameter estimation via the empirical characteristic function \cite{feuerverger1981efficiency}.

\emph{Choice of frequencies and trainability.---}%
The characteristic function may rapidly approach the shot noise level for moderately large $\bs \omega$. This can be understood intuitively from the cancellation of rapidly oscillating phase factors.
Indeed, for uniformly distributed $\bs\omega$ on the torus, namely for the kernel $K(\bs n-\bs m)=\delta_{\bs n,\bs m}$, Parseval's identity gives
$\ave_{\bs\omega} |\chi_\rho(\bs\omega)|^2 = \sum_{\bs n} p(\bs n)^2$, namely the collision probability of the GBS distribution,
which is typically exponentially small in the number of modes.
An exponentially large number of shots would then be needed to resolve the cost function,
as in the exponential concentration of quantum generative models \cite{rudolph2024trainability}.
The frequencies must therefore be concentrated around $\bs\omega=0$, and the question is by how much.
In Appendix~\ref{app:lower} we show that for any Gaussian state with no displacement
\begin{align}
    |\chi_\rho(\bs\omega)| 
    %&\geq \exp\Big[-2 \sum_{i=1}^{M} \sin(\omega_i/2)^2 \Cov(\hat n_i,\hat N)\Big] \nonumber \\ 
    &\geq \exp\Big[-\frac12 \|\bs\omega\|_\infty^2 \Var(\hat N)\Big],
    \label{eq:chi lower main}
\end{align}
where $\hat N = \sum_i \hat n_i$ is the total photon number operator, $\Var(\hat N)$ its variance, and $\|\bs\omega\|_\infty = \max_i |\omega_i|$.
%Both $\Cov(\hat n_i,\hat N)$ and $\Var(\hat N)$ are moments of the photon-number distribution. 
Since $\Var(\hat N)$ is a moment of the photon-number distribution, for the target state $\sigma$ it can be
estimated directly from the experimental data, without knowing $V_\sigma$, and used to choose $P(\bs\omega)$ in such a way that
the characteristic function stays above the shot noise.
For instance, if the $\omega_i$ are independent Gaussian variables with zero mean and variance $2/\lambda^2$, which corresponds to the Gaussian kernel
$K(\bs n-\bs m) = e^{-\|\bs n-\bs m\|^2/\lambda^2}$, then $\ave_{\bs\omega} |\chi_\rho(\bs\omega)| \geq e^{-\Var(\hat N)/\lambda^2}$ (Appendix~\ref{app:lower}). A
 bandwidth $\lambda^2 = \Var(\hat N)$, of the order of the fluctuations of the total number of photons, guarantees that
the characteristic function is at least $e^{-1}\simeq 0.37$ on average for any number of modes and photons.
%Alternatively, frequencies that are non-zero on $k$ modes only probe the $k$-mode marginals and satisfy $|\chi_\rho(\bs\omega)| \geq (2\|V_\rho\|_\infty)^{-k}$ for any bandwidth (Appendix~\ref{app:Photon Number Characteristic Function}), in analogy with the low-body contributions to the \mmd discussed in \cite{rudolph2024trainability}.

The same choice keeps the gradients of the characteristic function away from zero. If they were exponentially decreasing, then the distribution would be basically untrainable because of
a phenomenon analogous to barren plateaus \cite{mcclean2018barren,larocca2025barren}.
From Eq.~\eqref{eq:chi gaussian}, %Jacobi's formula 
we find (Appendix~\ref{app:trainability})
\begin{equation}
  \left\|\frac {d \chi_\rho(\bs \omega)}{d V_\rho}\right\|_\infty \geq
  \frac{|\chi_\rho(\bs\omega)|}{ \min_j |\cot(\omega_j/2)| +4N+2},
  \label{eq:grad lower main}
\end{equation}
where $N=\langle\hat N\rangle$ is the average number of photons.
For $\|\bs\omega\|_\infty$ of the order of $1/\Delta N$, with $\Delta N = \Var(\hat N)^{1/2}$,
the numerator is $\mathcal O(1)$ and the denominator is $\mathcal O(\Delta N+N)$, making the entire gradient at least of order $1/N$,
which is still acceptable as it does not decrease exponentially with the number of modes.

\emph{Generalization beyond the training set.---}%
Photon counting does not determine $V_\rho$ completely. Indeed, Eq.~\eqref{eq:chi gaussian} is invariant under symmetries (Appendix~\ref{app:trainability}), such as 
local phase rotations $a_j \to e^{i\theta_j} a_j$, and 
the covariance matrix can be learnt at most up to these transformations, which do not affect the photon-number statistics. 
Since a Gaussian state with no displacement has $M(2M+1)$ parameters, at most $2M^2$ of them are identifiable and,
as each frequency provides two real constraints, at least $T\geq M^2$ frequencies are necessary.
Numerically we find that this is also sufficient to identify generic states locally, although distinct states can share the same statistics (Appendix~\ref{app:trainability}).
%Moreover, all product states are stationary points of the cost function with respect to the correlations between the modes (Appendix~\ref{sec:Gradient of Photon Number Characteristic Function }), so training should be initialized away from such states, e.g.~from the calibrated covariance matrix.

The trained state is affected by the finite number of shots $S$ and of frequencies $T$.
Let $D_T(\rho,\sigma)$ be the cost function \eqref{eq:cost train} with $\chi_\sigma$ in place of $\chi_{\mathrm{exp}}$, namely without shot noise.
In Appendix~\ref{sec:Error analysis} we show that $D_T(\rho,\sigma) \leq 2 D_T(\rho,\mathrm{exp}) + 2\Delta_S^2$
for any state $\rho$, even when it depends on the measurement outcomes, as the trained state does.
By Eq.~\eqref{eq:shot noise level} the finite statistics then adds a term $\mathcal O(1/S)$, rather than $\mathcal O(S^{-1/2})$, to the trained cost.
As for the frequencies, the trained state can be certified a posteriori with frequencies that were not employed for training.
%If $\bs\omega_1,\dots,\bs\omega_T$ are test frequencies sampled from $P(\bs\omega)$, independently of the measurement outcomes and of the training frequencies,
%then with probability at least $1-2\delta$ (Theorem~\ref{thm:error})
%\begin{align}
%    \mmdm(\rho,\sigma) \leq{}& 4 D_T(\rho,\mathrm{exp}) + \frac{4\left(1+\sqrt{2\log(1/\delta)}\right)^2}{S}
%    \nonumber \\ & + \frac{8\log(1/\delta)}T.
%    \label{eq:S T bound main}
%\end{align}
%Hence $\mmdm(\rho,\sigma) = \mathcal O(\epsilon)$ is certified by a test cost $\mathcal O(\epsilon)$, with $S$ and $T$ of order $1/\epsilon$. 
In Appendix~\ref{sec:Error analysis} we show that $\mmdm(\rho,\sigma) = \mathcal O(\epsilon)$ is certified by a test cost $\mathcal O(\epsilon)$, with $S$ and $T$ of order $1/\epsilon$.
At variance with uniform bounds on the approximation of the kernel \cite{rahimi2007random}, where $T$ grows linearly with $M$ and as $\epsilon^{-2}$,
the above result does not depend on the number of modes or photons and does not require any cut-off on the photon number.

\emph{Learning Borealis.---}%
We use the samples of the Borealis experiment \cite{madsen2022quantum}, 
with $M=16$, $72$, $216$ (for two different brightness levels, high and low) and $288$ modes. 
As a reference we take the Borealis model, namely the Gaussian state obtained by applying the calibrated lossy transfer matrix 
to single-mode squeezed vacua with the calibrated squeezing parameters, both released with the samples; 
its covariance matrix is reconstructed from these parameters with the code of Ref.~\cite{liu_2023_7992736}, developed for Ref.~\cite{oh2024classical}.
The frequencies are chosen according to the theoretical prescriptions described above, with $\lambda^2=\Var(\hat N)$ and $T\geq M^2$; more details are provided in 
Appendix~\ref{app:Numerics}.

\begin{figure*}[t]
  \centering
  \includegraphics[width=0.95\textwidth]{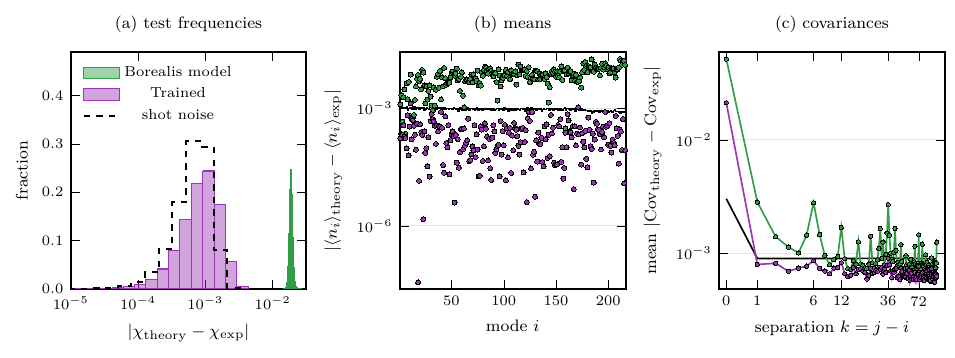}
  \caption{Borealis model and trained state for the 216-mode high-brightness dataset. The Borealis model (green) is the
    ground-truth Gaussian state whose covariance matrix is reconstructed from the released squeezing parameters and transfer
    matrix \cite{madsen2022quantum} with the code of Ref.~\cite{liu_2023_7992736}; the trained state (purple) is obtained by
    minimizing the cost function \eqref{eq:cost train}.
    (a) Distribution of $|\chi_{\rm theory}(\bs\omega_t)-\chi_{\rm exp}(\bs\omega_t)|$ over the ``test'' frequencies, which were not
    used for training, with logarithmic bins chosen separately for each histogram. The dashed line is the distribution expected
    from shot noise alone. %, namely for the exact state, for which $\chi_{\rm exp}-\chi_\sigma$ is approximately a circular complex Gaussian variable with variance $(1-|\chi_{\rm exp}|^2)/S$.
    (b) Error of the mean photon number of each mode; the black line is the standard error $[\Var_{\rm exp}(n_i)/S]^{1/2}$ of the
    measured values.
    %(c) Change of the error of the photon-number covariances, $|\Delta^{\rm B}_{ij}|-|\Delta^{\rm T}_{ij}|$, where
    %$\Delta_{ij}=\Cov_{\rm theory}(n_i,n_j)-\Cov_{\rm exp}(n_i,n_j)$ for the Borealis model (B) and the trained state (T):
    %blue entries are closer to the data after training, red entries farther. The diagonal contains the variances $\Var(n_i)$.
    (c) Error of the photon-number covariances
    $|\mathrm{Cov}_{\rm theory}(n_i,n_{j})-\mathrm{Cov}_{\rm exp}(n_i,n_{j})|$,
    averaged over all pairs of modes
    at the same separation $k=j-i$: $k=0$ gives the variances (horizontal axis logarithmic in $1+k$).
    The black line shows an estimate of the statistical error of the measured values.
  }
  \label{fig:ndiff}
\end{figure*}

\begin{figure*}[t]
  \centering
  \includegraphics[width=0.95\textwidth]{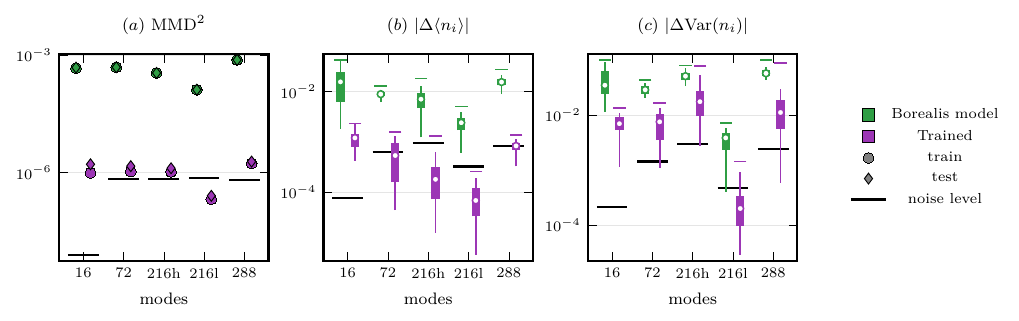}
  \caption{Borealis model (green) and trained state (purple), as in Fig.~\ref{fig:ndiff}, compared with the experimental samples
    for all the datasets, labelled by the number of modes; for 216 modes two brightness levels, high (h) and low (l), are
    considered. Here $\Delta$ denotes the difference between theory and experiment.
    (a) Cost function \eqref{eq:cost train} on the training (circles) and test (diamonds) frequencies; the black lines show the
    shot-noise level \eqref{eq:shot noise level}.
    (b) Distribution over the modes of $|\Delta\langle n_i\rangle|$: median (dots), $25\%$--$75\%$ quantiles (thick bars),
    $5\%$--$95\%$ quantiles (thin bars) and maximum (ticks); the black lines show the median standard error of the measured
    $\langle n_i\rangle_{\rm exp}$.
    (c) Same as (b) for the variances, $|\Delta\Var(n_i)|$; the black lines show the median standard error of the measured
    $\Var_{\rm exp}(n_i)$, estimated from the fourth cumulant of $n_i$ in the Borealis model.
  }
  \label{fig:results}
\end{figure*}

In Fig.~\ref{fig:ndiff} we show the numerical results for the 216-mode high-brightness device. 
The characteristic functions and the first moments of the trained model agree with the experimental data with far better precision than those of the Borealis model, 
with errors that are between one and two orders of magnitude smaller. 
The largest errors are in the variances, while those on the covariances of the Borealis model peak at the mode separations $k=1$, $6$ and $36$, the delays of the three loops of the interferometer, 
and are reduced to the noise level by training [Fig.~\ref{fig:ndiff}(c)]. 
Fig.~\ref{fig:results} summarizes the results for all the datasets, with the variances in panel (c). 
The test cost of the trained states is 270 to 510 times lower than that of the Borealis model and, for the four datasets with about $10^6$ samples, 
within a factor of three of the shot-noise level \eqref{eq:shot noise level}, with mean photon numbers reproduced within the statistical error of the data 
(see Appendix~\ref{app:Numerics} for 16 modes, and for training without the Borealis model as starting point).

\emph{Guarantees.---}%
For arbitrary distributions a small MMD does not imply a small total variation distance (TV) \cite{crognaletti2026train}.
Our setting is different since the model and, to the extent that the experiment is described by a Gaussian state, the target belong to the same family
with $2M^2$ identifiable parameters.
In Appendix~\ref{app:tv} we show that, for mixed states whose covariance matrices are close enough, 
$\TV(p,q)\leq c_\gamma \sqrt{D_T(\rho,\sigma)}$, 
where $c_\gamma$ depends on how well the chosen frequencies identify the state. 
The estimation is locally stable, but the bound is too loose to certify the present data: with $\lambda^2 = \Var(\hat N)$ the constant grows from $2\times10^{5}$ for $M=16$ to $2\times10^{8}$ for $M=288$.
This growth is compatible with a power law in our preliminary analysis, but can be exponential for other states,
and its scaling requires further studies.

A small MMD does, however, guarantee accurate expectation values, for any two distributions, so the analogy is with shadow tomography \cite{aaronson2018shadow,huang2020predicting}, where expectation values are predicted without learning the state. 
These include the photon-number correlators that are used to benchmark GBS experiments \cite{phillips2019benchmarking}, 
provided that the outcomes are weighted with the Gaussian window of the kernel, which suppresses rare outcomes with many photons. 
In Appendix~\ref{app:moments} we show that the squared MMD is a weighted sum of the squared errors on all these correlators: 
in our datasets the root-mean-square errors on the windowed mean photon numbers and pair correlators are at most $0.84$ and $0.99$ times the MMD, 
which the test costs estimate at about $10^{-3}$ for the trained states [Fig.~\ref{fig:results}(a)].

\emph{Conclusions.---}%
We have shown that the Gaussian state behind a GBS experiment can be learnt from its photon-number samples with classical resources only.
The key ingredients are a closed-form expression of the photon-number characteristic function, which makes the MMD and its gradient
efficiently computable for any number of photons and any amount of loss, an estimator that removes the bias due to shot noise,
and a choice of the kernel, based on the measured fluctuations of the total photon number, that avoids the concentration of the characteristic function.
As for IQP circuits, GBS distributions are thus hard to sample from yet easy to train.
A small cost guarantees accurate photon-number correlators, evaluated within a Gaussian window.
The learnt state provides a ground truth inferred from the
very samples that have to be validated, a test of the Gaussian hypothesis through the comparison between the residual cost and the shot-noise level,
and the parameters with which a different device can reproduce the experiment.
The same cost function can be used to calibrate a device from its own samples, and to train GBS devices as generative models of other data \cite{rubio2026efficient}.
Extensions to other GBS experiments are left to future applications, as well as updating the theory to focus on threshold detectors \cite{quesada2018gaussian}. 

\emph{Note added.---}%
While completing this manuscript we became aware of Ref.~\cite{rubio2026efficient}, which independently obtains the expression of the MMD in terms of photon-number characteristic functions and their closed form for Gaussian states. 
Nonetheless, our works differ in scope, with the present work being more targeted at device verification, partial tomography and 
experimental reproducibility, while \cite{rubio2026efficient} mainly focuses on generative machine learning applications.  

\begin{acknowledgments}
\emph{Acknowledgments.---}%
This work is supported by the European Union’s Horizon Europe research and innovation program
under the EPIQUE Project (Grant Agreement No. 101135288). ULA also acknowledges support from the Danish National Research Foundation, Center for Macroscopic Quantum States (bigQ, DNRF0142), EU project CLUSTEC (grant agreement no. 101080173), EU ERC project
ClusterQ (grant agreement no. 101055224, ERC-2021-ADG), and the Innovation Fund Denmark (ScaleQ). 
The authors thank 
Timour Korsak Javar Magnier,
Dominic Branford,
and
Antonio Anna Mele for discussions. 

\emph{AI statement.---}%
The main theoretical results, namely the closed-form expression of the \mmd cost, its shot-noise limit
and the trainability analysis, Eqs.~\eqref{eq:gbs}--\eqref{eq:grad lower main},
were derived by the authors, together with an initial code able to train the covariance matrix for up to 216 modes, 
reproducing the samples more accurately than the Borealis calibration. 
AI (Claude, Anthropic) was used to draft and revise manuscript sections, to optimize the code, 
to tighten the error analysis of Appendix~\ref{sec:Error analysis} (the initial version used the bounds of \cite{rahimi2007random} and the truncation techniques of \cite{mele2025achievable}), 
and to derive and numerically evaluate the guarantees of Appendices~\ref{app:tv} and~\ref{app:moments}, including the code to compute their constants. 
All AI-generated material has been checked by the authors, who take full responsibility for the content of the manuscript.
\end{acknowledgments}

\bibliography{biblio}

\clearpage
\onecolumngrid
\appendix
\setcounter{secnumdepth}{1} % the prl style does not number the sections: number the appendices (A, B, ...) and their equations

\section{Photon Number Characteristic Function}%
\label{app:Photon Number Characteristic Function}
We want to compute the photon number characteristic function from Eq.~\eqref{eq:chi}. 
We exploit the fact that Gaussian states can be written as \cite{serafini2023quantum}
\begin{align}
  \hat \rho &= \frac1{(2\pi)^M} \int_{\mathbb{R}^{2M}} d\bs r\; \chi_G(\bs r) \hat D_{\bs r}, 
  &
  \chi_G(\bs r) &= e^{-\frac12 \bs r^T \Omega^T V\Omega \bs r + i \bs r^T\Omega^T \bs \mu}, 
                &
  \Omega  &= \begin{pmatrix}
  0 & \openone\\
  -\openone & 0\\
  \end{pmatrix},
\end{align}
where $V$ is the covariance matrix ($V=\sigma/2$ using the notation of \cite{serafini2023quantum}), $\mu$ 
the first moment, and $\hat D_{\bs r} = e^{i \bs r^T\Omega \hat{\bs r}} = 
e^{-\bs \alpha\cdot \bs a^\dagger +\bs\alpha^*\cdot \bs a} = \hat D_{-\bs \alpha}$ is the displacement 
operator. In order to evaluate Eq.~\eqref{eq:chi} we need to compute then 
\begin{equation}
  \Tr[\hat D_{-\alpha} e^{i\omega \hat n} ] = \sum_n \bra n D_{-\alpha} \ket n e^{i\omega n} 
  = e^{-|\alpha|^2/2} \sum_n L_n(|\alpha|^2) e^{i\omega n} = \frac{e^{-\frac{i}2 |\alpha|^2 \cot(\omega/2)}}{1-e^{i\omega}}
  = \frac{e^{-\frac{i}4 (x^2+p^2) \cot(\omega/2)}}{1-e^{i\omega}},
\end{equation}
where the trace is regularized by replacing $e^{i\omega}$ with $e^{i\omega-\epsilon}$, with $\epsilon\to0^+$ at the end, and we used the Fock matrix elements of the displacement operator \cite{cahill1969ordered} and the generating function of the Laguerre polynomials.
Generalizing the above expression to multiple modes we get 
\begin{align}
  \chi_\rho(\bs \omega) &= \langle e^{i\bs\omega\cdot\hat{\bs n}}\rangle_\rho = 
  \frac1{(2\pi)^M\prod_{j=1}^M (1-e^{i\omega_j})} \int_{\mathbb{R}^{2M}} d\bs r\; 
  e^{-\frac12 \bs r^T \left(\Omega^T V\Omega  +i K\right)\bs r+ i \bs r^T\Omega^T \bs\mu} 
                     \\ & = 
                   \frac{e^{-\frac12 \bs\mu^T\Omega \left(\Omega^T V\Omega  +i K\right)^{-1}\Omega^T \bs\mu}}{\prod_{j=1}^M (1-e^{i\omega_j}) \det(\Omega^T V\Omega +i K )^{1/2} }  =
                     \frac{e^{-\frac12  \bs\mu^T\left(V  +i K\right)^{-1} \bs\mu}}{\det(\openone-W)^{1/2} \det(V +i K )^{1/2} } 
                     \\ &  =e^{-\frac12  \bs\mu^T\left(V  +i K\right)^{-1} \bs\mu} \times 
                     \det\left(V(\openone-W) + \frac{\openone+W}2 \right)^{-1/2},
\end{align}
where, with the quadratures ordered as $(x_1,\dots,x_M,p_1,\dots,p_M)$ as in the above $\Omega$,
\begin{align}
  K &= \frac12 \begin{pmatrix} \cot\frac{\bs\omega}2 & 0 \\ 0 &  \cot\frac{\bs\omega}2 \end{pmatrix} ,
    &
  W &= \begin{pmatrix} e^{i\bs\omega} & 0 \\ 0 &  e^{i\bs\omega} \end{pmatrix},
\end{align}
and $\cot\frac{\bs\omega}2$ and $e^{i\bs\omega}$ are the $M\times M$ diagonal matrices with entries $\cot\frac{\omega_j}2$ and $e^{i\omega_j}$. 
Using $\openone/2+iK = (\openone-W)^{-1}$ we then get 
\begin{equation}
  \chi_\rho(\bs \omega)  = \sqrt{\frac{e^{-\bs\mu_\rho^T\left(\openone+(\openone-W)(V_\rho-\openone/2)\right)^{-1}(\openone-W) \bs\mu_\rho}}{\det[\openone+(\openone-W)(V_\rho-\openone/2)]}},
  \label{eq:chi gaussian mu}
\end{equation}
where $V_\rho$ is the state's covariance matrix, normalized such that $V_\rho=\openone/2$ for the vacuum state, $\bs\mu_\rho$ is a vector with the state's first moments,   and $W$ is a diagonal matrix with entries $e^{i \omega_j}$. 
For $\bs\mu_\rho=0$ this is Eq.~\eqref{eq:chi gaussian}. 

The square roots in the above expressions are defined by continuity from $\chi_\rho(\bs 0)=1$. 
For a numerical evaluation the following result is useful. 
\begin{lemma}\label{lemma:branch}
  Let $Q=V+\openone/2$ and $B=\openone-Q^{-1}$. Then $\|B\|_\infty<1$, $\openone+(\openone-W)(V-\openone/2) = (\openone-WB)Q$ and, for $\bs\mu=0$, 
  \begin{equation}
    \chi_\rho(\bs \omega) = \det(Q)^{-1/2} \prod_{\ell=1}^{2M} u_\ell^{-1/2},
    \label{eq:chi branch}
  \end{equation}
  where $u_\ell$ are the pivots of the LU decomposition without pivoting of $A=\openone-WB \equiv L U$, namely the diagonal elements of $U$, 
  which satisfy $\Re[u_\ell]>0$, and all the square roots are the principal ones. 
\end{lemma}
We recall that the LU decomposition is the matrix form of Gaussian elimination, with $L$ lower triangular with ones on the diagonal 
and $U$ upper triangular. At the $\ell$th step of the elimination, multiples of the $\ell$th row are subtracted from the rows below it, 
in order to cancel their $\ell$th entry. This requires a division by the $\ell$th diagonal entry of the current matrix, which is called the pivot $u_\ell$ 
and ends up on the diagonal of $U$, so that $\det A=\prod_\ell u_\ell$. By default, numerical routines exchange the rows before each step, 
to bring the largest available entry of the column to the pivot position. This operation is called pivoting, and here it must be avoided: 
when the rows are exchanged the pivots are different, and their real part can be negative. 
\begin{proof}
  The factorization follows from $(\openone-WB)Q = Q-W(Q-\openone)$, while $\|B\|_\infty<1$ since the eigenvalues of $B$ are 
  $(v-\frac12)/(v+\frac12)$, where $v>0$ are those of $V$. 
  Since $W$ is unitary, $|\bs x^\dagger WB\bs x|\leq\|\bs x\|\,\|B\bs x\|<\|\bs x\|^2$, and hence the matrix $A=\openone-WB$ satisfies 
  \begin{equation}
    \Re[\bs x^\dagger A\bs x]>0 \quad \text{for all }\bs x\neq 0. 
    \label{eq:positive real}
  \end{equation}
  A matrix with this property is invertible, as $A\bs x=0$ implies $\bs x^\dagger A\bs x=0$ and thus $\bs x=0$. Moreover, the property is inherited by: 
  (i) the inverse matrix, because setting $\bs y=A\bs x$ we get $\bs y^\dagger A^{-1}\bs y=\bs x^\dagger A^\dagger\bs x=(\bs x^\dagger A\bs x)^*$, 
  which has the same real part as $\bs x^\dagger A\bs x$; 
  (ii) the principal submatrices, namely the blocks obtained by keeping the same subset of rows and columns, because it suffices to take $\bs x$ 
  with non-zero entries only in that subset; 
  (iii) the Schur complements, namely the matrices that are left after eliminating some of the unknowns. Indeed, write the linear system $A\bs x=\bs y$ in blocks, 
  \begin{equation}
    \begin{pmatrix} A_{11} & A_{12}\\ A_{21} & A_{22}\end{pmatrix}
    \begin{pmatrix} \bs x_1 \\ \bs x_2\end{pmatrix} = 
    \begin{pmatrix} \bs y_1 \\ \bs y_2\end{pmatrix},
    \label{eq:schur}
  \end{equation}
  where $A_{11}$ is the upper-left $k\times k$ block, which is invertible by (ii). Solving the first $k$ equations for $\bs x_1$ and 
  substituting the result in the remaining ones gives $S\bs x_2=\bs y_2-A_{21}A_{11}^{-1}\bs y_1$, where $S=A_{22}-A_{21}A_{11}^{-1}A_{12}$ 
  is the Schur complement. For $\bs y_1=0$ this reads $S\bs x_2=\bs y_2$, while $\bs x=A^{-1}\bs y$ says that $\bs x_2$ is the lower-right block of $A^{-1}$ 
  applied to $\bs y_2$. Since $\bs y_2$ is arbitrary, that block is $S^{-1}$. It satisfies Eq.~\eqref{eq:positive real} by (i) and (ii), 
  and then so does its inverse $S$, by (i). 

  Gaussian elimination without row exchanges eliminates the unknowns one at a time, in their order. After $\ell-1$ steps the matrix of the remaining 
  system is the Schur complement $S$ with $k=\ell-1$ ($S=A$ for $\ell=1$), and the next pivot is its first entry, $u_\ell=S_{11}$. 
  Taking $\bs x=(1,0,\dots,0)$ in Eq.~\eqref{eq:positive real}, written for $S$, gives $\Re[u_\ell]>0$. 
  Therefore, the LU decomposition without pivoting exists, as no pivot vanishes, and each pivot has a positive real part. 
  Replacing $\bs\omega$ with $s\bs\omega$, the pivots are continuous functions of $s\in[0,1]$ that never cross the branch cut of the principal square root, 
  so the right hand side of Eq.~\eqref{eq:chi branch} is continuous in $s$. Moreover, it is equal to one for $s=0$, where $\openone-B=Q^{-1}$, 
  and its square is equal to that of $\chi_\rho(s\bs\omega)$, which never vanishes. 
\end{proof}

%On the other hand, the principal square root of the whole determinant in Eq.~\eqref{eq:chi gaussian} always has a non-negative real part, 
%and hence it is equal to $-\chi_\rho(\bs\omega)$ whenever $\Re[\chi_\rho(\bs\omega)]<0$. 
%
%The same factorization provides a lower bound that is valid for all frequencies. By Weyl's inequalities between eigenvalues and singular values, 
%$|\det(\openone-WB)| \leq \prod_\ell (1+|b_\ell|)$, where $b_\ell$ are the eigenvalues of $B$, and hence 
%\begin{equation}
%  |\chi_\rho(\bs \omega)| \geq \prod_{\ell=1}^{2M} \left[2\max\left(v_\ell,1/2\right)\right]^{-1/2},
%  \label{eq:chi uniform}
%\end{equation}
%where $v_\ell$ are the eigenvalues of $V$. If $\bs\omega$ is non-zero on $k$ modes only, then the rows of $(\openone-W)(V-\openone/2)$ 
%vanish outside the corresponding $2k\times 2k$ block. Accordingly, Eqs.~\eqref{eq:chi gaussian} and~\eqref{eq:chi uniform} hold with 
%$V$ replaced by that block, whose eigenvalues are not larger than $\|V\|_\infty$, and $|\chi_\rho(\bs \omega)| \geq (2\|V\|_\infty)^{-k}$.

\section{Characteristic function lower bound}%
\label{app:lower}

The characteristic function may become rapidly close to shot noise for moderately large $\bs \omega$. This 
can be understood from the rotating wave approximations where rapidly oscillating frequencies average to zero. 
Indeed, for uniformly distributed $\bs\omega$ on the torus, Parseval's identity gives 
$\ave_{\bs\omega} |\chi_\rho(\bs\omega)|^2 = \sum_{\bs n} p(\bs n)^2$, namely the collision probability of the GBS distribution, 
which is typically exponentially small in the number of modes. 

To find a lower bound on $\chi_\rho$ we focus on Gaussian states with no displacement and we order the quadratures as 
$(x_1,\dots,x_M,p_1,\dots,p_M)$. Let $n_i = \langle \hat n_i\rangle$ be the average photon number in mode $i$, $N=\sum_i n_i$, 
and $\hat N = \sum_i \hat n_i$ the total photon number operator. 

\begin{lemma}\label{lemma:chi lower}
  For any Gaussian state $\rho$ with no displacement and covariance matrix $V_\rho=V$
  \begin{equation}
    |\chi_\rho(\bs\omega)| \geq e^{-2 
    \sum_{i=1}^{M} \sin(\omega_i/2)^2 \Cov(\hat n_i,\hat N)} \geq e^{-\frac12 \|\bs\omega\|_\infty^2 \Var(\hat N)},
    \label{eq:chi lower}
  \end{equation}
  where $\|\bs\omega\|_\infty = \max_i |\omega_i|$, while the covariance between the photon number in mode $i$ and the total photon number, and the variance of the latter, are 
  \begin{align}
    \Cov(\hat n_i,\hat N) &= \frac{[V^2]_{i,i}+[V^2]_{i+M,i+M}}2 - \frac14 \geq 0, &
    \Var(\hat N) &= \sum_{i=1}^M \Cov(\hat n_i,\hat N) = \frac{\Tr[V^2]}2 - \frac M4.
    \label{eq:cov bound}
  \end{align}
\end{lemma}
\begin{proof}
Fixing $A = (\openone-W)(V-\openone/2)$ and $B=A+A^\dagger + AA^\dagger$, so that $(\openone+A)(\openone+A)^\dagger = \openone+B$, and using $\log\det(\openone+B)\leq \Tr[B]$ we get 
\begin{align}
  |\chi_\rho(\bs\omega)|^4 = \det(\openone+A)^{-1}\det(\openone+A^\dagger)^{-1} = \det(\openone+B)^{-1} \geq e^{-\Tr[B]}.
\end{align}
Since $\openone-W+\openone-W^\dagger = (\openone-W)(\openone-W^\dagger) = \mathrm{diag}[ 4 \sin(\bs \omega/2)^2]$, we find 
\begin{equation}
  \Tr[B] = 4 \sum_{i=1}^{2M} \sin(\omega_i/2)^2 [V-\openone/2+(V-\openone/2)^2]_{ii} = 4 \sum_{i=1}^{2M} \sin(\omega_i/2)^2 [V^2-\openone/4]_{ii},
\end{equation}
with $\omega_{i+M}=\omega_i$. From Wick's theorem (see also \cite{cardin2024photon}) the photon-number covariances are 
\begin{equation}
  \Cov(\hat n_i,\hat n_j) = \frac{V_{i,j}^2+V_{i,j+M}^2+V_{i+M,j}^2+V_{i+M,j+M}^2}2 - \frac{\delta_{ij}}4 = 
  |\langle a_i^\dagger a_j \rangle|^2 + |\langle a_i a_j \rangle|^2 + \delta_{ij} n_i,
  \label{eq:photon cov}
\end{equation}
so $[V^2-\openone/4]_{i,i}+[V^2-\openone/4]_{i+M,i+M} = 2\sum_j \Cov(\hat n_i,\hat n_j) = 2 \Cov(\hat n_i,\hat N)$, which 
proves the first inequality in Eq.~\eqref{eq:chi lower} and the equalities in Eq.~\eqref{eq:cov bound}. 
The second inequality follows from $\sin(x/2)^2\leq x^2/4$, as all the covariances in Eq.~\eqref{eq:photon cov} are non-negative. 
\end{proof}

Both quantities in Eq.~\eqref{eq:cov bound} are moments of the photon-number distribution. Therefore, for the target state $\sigma$ they can be 
estimated directly from the experimental data, without knowing $V_\sigma$, as the sample covariance between the number of photons detected in mode $i$ 
and the total number of detected photons. Eq.~\eqref{eq:chi lower} can then be used to choose $P(\bs\omega)$ from the data, in such a way that 
the characteristic function stays above the shot noise. 
For instance, if the $\omega_i$ are independent Gaussian variables with zero mean and variance $2/\lambda_i^2$ then, from Jensen's inequality, 
\begin{equation}
  \ave_{\bs\omega} |\chi_\rho(\bs\omega)| \geq e^{-\sum_{i=1}^M \Cov(\hat n_i,\hat N) \left(1-e^{-\lambda_i^{-2}}\right)} 
  \geq e^{-\sum_{i=1}^M \frac{\Cov(\hat n_i,\hat N)}{\lambda_i^2}},
  \label{eq:chi lower ave}
\end{equation}
which is $\mathcal O(1)$ whenever the bandwidths $\lambda_i$ are such that the last exponent is $\mathcal O(1)$, e.g.~for $\lambda_i^2 = \Var(\hat N)$. 

The scaling of the bandwidth with the number of photons can be understood from the upper bounds 
\begin{align}
  \Cov(\hat n_i,\hat N) &\leq 2 n_i (1+\nu), &
  \Var(\hat N) &\leq 2 N (1+\nu) \leq 2N(1+N),
  \label{eq:cov upper}
\end{align}
where $\nu\leq N$ is the largest eigenvalue of the matrix $\langle a_i^\dagger a_j\rangle$, namely the largest average number of photons in a single (possibly delocalized) mode. 
Indeed, the Gram matrix of the operators $(a_1,\dots,a_M,a_1^\dagger,\dots,a_M^\dagger)$ is positive semidefinite, 
which extends the operator Cauchy-Schwarz inequality \cite{mandel1996optical} to 
$\sum_j |\langle a_i a_j \rangle|^2 \leq n_i (1+\nu)$, while $\sum_j |\langle a_i^\dagger a_j \rangle|^2 \leq n_i \nu$ 
by definition of $\nu$, so Eq.~\eqref{eq:cov upper} follows by summing Eq.~\eqref{eq:photon cov} over $j$. 
Although $\nu$ cannot be estimated from photon-number measurements, these bounds clarify the scaling: 
the lower bound \eqref{eq:chi lower} is $\mathcal O(1)$ provided that $\|\bs\omega\|_\infty = \mathcal O(1/\Delta N)$, where 
$\Delta N = \Var(\hat N)^{1/2} \leq [2N(1+\nu)]^{1/2}$ is the standard deviation of the total photon number. 
In the worst case, where all photons occupy a single mode and $\nu\simeq N$, this requires $\omega_i = \mathcal O(1/N)$, 
while $\omega_i = \mathcal O(N^{-1/2})$ suffices when $\nu=\mathcal O(1)$. 
The bound is tight up to second order in $\bs\omega$ when all the $\omega_i$ are equal, as $\chi_\rho$ is then the characteristic function of $\hat N$. 

%The above restriction only concerns frequencies with support on all the modes. 
%If $\bs\omega$ is non-zero on $k$ modes only, then $\chi_\rho(\bs\omega)$ is the characteristic function of a $k$-mode marginal, 
%the determinant in Eq.~\eqref{eq:chi gaussian} reduces to that of a $2k\times 2k$ matrix and, as shown in 
%Appendix~\ref{app:Photon Number Characteristic Function}, $|\chi_\rho(\bs\omega)| \geq (2\|V_\rho\|_\infty)^{-k}$ for all such $\bs\omega$. 
%Kernels built from such local frequencies are therefore free from concentration for any bandwidth, in analogy with the 
%low-body contributions to the \mmd discussed in \cite{rudolph2024trainability}. 

\section{Gradients and trainability}%
\label{app:trainability}

Although there is no need to explicitly compute the gradient of the cost function, as that can be efficiently 
obtained in numerical libraries via automatic differentiation, we study the strength of the gradient. 
If it is exponentially decreasing, then the distribution would effectively be untrainable because of 
a phenomenon analogous to barren plateaus \cite{mcclean2018barren,larocca2025barren}. 

As before, we focus on Gaussian states with no displacement. From Eq.~\eqref{eq:chi gaussian}, using Jacobi's formula 
$d \det(A) = \det(A)\Tr[A^{-1}dA]$ we get 
\begin{align}
  d \chi_\rho(\bs \omega) &= -\frac12 \chi_\rho(\bs\omega) \Tr[\left(\openone+(\openone-W)(V_\rho-\openone/2)\right)^{-1} (\openone-W) d V_\rho] \label{eq:dchi}
  \\ &= -\frac12 \chi_\rho(\bs\omega) \Tr[\left((\openone-W)^{-1}+(V_\rho-\openone/2)\right)^{-1} d V_\rho],
%  \\ &= -\frac12 \chi_\rho(\bs\omega) \Tr[(\openone-W)^{1/2} \left(\openone+(\openone-W)^{1/2}(V_\rho-\openone/2)(\openone-W)^{1/2}\right)^{-1} (\openone-W)^{1/2} d V_\rho],
  %\\&= -\frac14 \chi_\rho(\bs\omega) \Tr[\left(\openone+(\openone-W)(V_\rho-\openone/2)\right)^{-1} (\openone-W) (d V_\rho+ d V_\rho^T)]
  %\\&= -\frac14 \chi_\rho(\bs\omega) \Tr\left\{[\left(\openone+(\openone-W)(V_\rho-\openone/2)\right)^{-1} (\openone-W) + (\openone-W)\left(\openone+(V_\rho-\openone/2)(\openone_W)\right)^{-1} ] d V_\rho\right\}
\end{align}
where, for $\omega_j\neq 0$, we used $(AB)^{-1}=B^{-1}A^{-1}$ multiple times in order to have a symmetric expression at the end, with 
\begin{equation}
  \frac {d \chi_\rho(\bs \omega)}{d V_\rho} = 
%   -\frac12 \chi_\rho(\bs\omega) (\openone-W)^{1/2} \left(\openone+(\openone-W)^{1/2}(V_\rho-\openone/2)(\openone-W)^{1/2}\right)^{-1} (\openone-W)^{1/2}.
   -\frac12 \chi_\rho(\bs\omega) \left((\openone-W)^{-1}+(V_\rho-\openone/2)\right)^{-1} .
\end{equation}
Therefore, since the norm of the inverse of a matrix is bounded from below by the inverse of the norm of any of its columns, 
\begin{align}
  \left\|\frac {d \chi_\rho(\bs \omega)}{d V_\rho}\right\|_\infty &\geq 
  \frac{|\chi_\rho(\bs\omega)|}{2 \min_i \sqrt{[V_\rho^2]_{ii}+\cot(\omega_i/2)^2/4}}
  \geq 
  \frac{|\chi_\rho(\bs\omega)|}{ \min_j |\cot(\omega_j/2)| +4N+2},
  \label{eq:grad lower}
\end{align}
where $i$ runs over the $2M$ quadratures, with $\omega_{i+M}=\omega_i$, and we used $(\openone-W)^{-1}-\openone/2 = \frac i2 \cot(\bs\omega/2)$ and $\|V_\rho\|_\infty \leq 2N+1$ \cite{mele2025achievable}. 
In Eq.~\eqref{eq:chi lower} we have shown that the numerator is $\mathcal O(1)$ provided that $\|\bs\omega\|_\infty = \mathcal O(1/\Delta N)$. 
When $\|\bs\omega\|_\infty$ is of that order, and not smaller, the denominator in the gradient is $\mathcal O(\Delta N+N)$, making the entire gradient at least of order $1/N$, 
which is still acceptable as it does not decrease exponentially with the number of modes. 
For smaller frequencies the gradient necessarily vanishes, linearly in $\|\bs\omega\|_\infty$, since $\chi_\rho(\bs 0)=1$ for all states. 
The bound \eqref{eq:grad lower} concerns each characteristic function, namely the sensitivity of the quantities that enter the cost function: 
it excludes that the signal is exponentially suppressed, as in barren plateaus, but not that the gradient of the cost function vanishes at specific points, such as those discussed below. 

\subsection{Symmetries}

The cost function has, however, flat directions. Indeed, Eq.~\eqref{eq:chi gaussian} is invariant under $V_\rho\to O V_\rho O^T$ for every orthogonal matrix $O$ that commutes with $W$, 
namely that acts on the quadratures $(x_j,p_j)$ of each mode $j$ with a $2\times 2$ orthogonal matrix $O_j$. 
Rotations are the local phase rotations $a_j \to e^{i\theta_j} a_j$, so $V_\rho$ can only be learnt up to these $M$ parameters. 
The reflection $p_j\to-p_j$ for all $j$ is the complex conjugation $\rho\to\rho^*$, which is not a local phase rotation, 
while the reflection of a subset of modes is the partial transposition with respect to those modes: the resulting matrix is the covariance matrix 
of another Gaussian state, with the same photon-number distribution, if and only if it satisfies the uncertainty relation, namely 
if and only if $\rho$ has a positive partial transpose with respect to those modes \cite{simon2000peres}. 
Since a Gaussian state with no displacement has $M(2M+1)$ parameters, at most $2M^2$ of them are identifiable and, 
as each frequency provides two real constraints, at least $T\geq M^2$ frequencies are necessary. 
Numerically we find that this is also sufficient for generic states: for up to six modes and $T\geq M^2$ random frequencies 
the Jacobian of the map $V_\rho \mapsto \{\chi_\rho(\bs\omega_t)\}$ has rank $2M^2$. 
This guarantees that generic states are identified locally, up to the above symmetries, but not globally: distinct states that are not related by these symmetries can have the same photon-number distribution. 
For instance, consider two modes with the same local covariance matrix $\mathrm{diag}(a_1,a_2)$ in the quadratures $(x_j,p_j)$, and with correlations 
$\langle x_1x_2\rangle=\langle p_1p_2\rangle=c$ and $\langle x_1p_2\rangle=\langle p_1x_2\rangle=d$. 
Expanding the determinant in Eq.~\eqref{eq:chi gaussian} one finds that the characteristic function depends on $c$ and $d$ only through $c^2+d^2$ and $\delta^2-\delta(a_1-a_2)^2/2$, where $\delta=c^2-d^2$: 
the two values $\delta$ and $(a_1-a_2)^2/2-\delta$ thus give the same photon-number distribution, e.g.~$(c^2,d^2)=(7,1)/200$ and $(3,5)/200$ for $a_1=1$ and $a_2=6/5$, which both describe mixed states. 
These states are not related by the above symmetries, because $|\delta|$ is the modulus of the determinant of the $2\times2$ matrix of the correlations, which is invariant under local orthogonal transformations, 
and the Jacobian has full rank at both of them. 
In general, the learnt state is thus one of the Gaussian states that are compatible with the measured statistics, which is what is needed to validate or to reproduce an experiment, 
while selecting among them requires prior information, e.g.~the calibrated model as starting point. 
Moreover, thermal states with diagonal $V_\rho$ are invariant under all the local phase rotations and, accordingly, 
they are critical points of the cost function with respect to all the squeezing and interferometer parameters. 
Training should then be initialized away from such states (see subsection below).

\subsection{Covariance matrix parametrization}%
%\label{sec:Gradient of Photon Number Characteristic Function }

We focus on Gaussian states with no displacement. From Eq.~\eqref{eq:dchi} we get 
\begin{align} \label{eq:grad mmd empirical}
  G&= 
  \frac{d\mmdemp(\rho,\mathrm{exp})}{d V_\rho}  = -\frac 1T \sum_{t=1}^T \Re\left[
    \chi_\rho(\bs \omega_t)\left(\chi_\rho(\bs \omega_t) - \chi_{\mathrm{exp}}(\bs \omega_t)\right)^*
    \left(\openone+(\openone-W_t)(V_\rho-\openone/2)\right)^{-1} (\openone-W_t)
  \right], 
\end{align}
where $W_t$ is the $W$ matrix constructed with vector $\bs\omega_t$. 
In order to stay within the space of covariance matrices we can use a parametrization $V=S D S^T$, with $S=\frac{\openone+\Omega \tilde H}{\openone-\Omega \tilde H}$, where $\tilde H = H+H^T$, $H$ is a lower triangular matrix so $\tilde H$ is symmetric, $\openone-\Omega\tilde H$ is assumed to be invertible, and $D$ diagonal with elements $1/2 + e^{h_i}$, to get 
\begin{equation}
  \frac {d V_\rho}{d h_i} = e^{h_i}(S \ket i \bra i S^T  + 
  S \ket {i+M}  \bra {i+M} S^T).
\end{equation}
from which we get 
\begin{align}
  \frac{d\mmdemp(\rho,\mathrm{exp})}{d h_i}  = e^{h_i}[(S^TGS)_{i,i}+(S^TGS)_{i+M,i+M}].
\end{align}
Moreover, using $S=2/(\openone-\Omega \tilde H)-\openone$, which implies $(\openone-\Omega \tilde H)^{-1} = (S+\openone)/2$, we get 
\begin{align}
  \frac{d S}{d H_{ij}} &= + \frac{2}{\openone-\Omega \tilde H}\Omega(\ket i \bra j + \ket j \bra i )\frac{1}{\openone-\Omega \tilde H}
    = (S+\openone)\Omega\frac{\ket i \bra j + \ket j \bra i}{2}(S+\openone),
    \\
  \frac {d V_\rho}{d H_{ij}} &= 
     (S+\openone)\Omega\frac{\ket i \bra j + \ket j \bra i}{2}(S+\openone) D S^T -
     SD(S^T+\openone)\frac{\ket i \bra j + \ket j \bra i}{2}\Omega(S^T+\openone).
\end{align}
Defining $
F = (S+\openone)DS^TG(S+\openone)\Omega% - \Omega(S^T+\openone)GSD(S^T+\openone)
$, we note that the second part in the above expression is simply due to $F^T$, so we finally get 
\begin{align}
  \frac{d\mmdemp(\rho,\mathrm{exp})}{d H_{ij}}  = \frac{(F+F^T)_{ij} + (F+F^T)_{ji}}{2}
  = F_{ij}+ F_{ji}.
\end{align}
Note that for $H=0$ the covariance matrix $V_\rho=D$ describes a thermal state, for which $G$ is diagonal and $F+F^T=0$:
as already discussed,  the gradient with respect to $H$ vanishes and $H$ must be initialized away from zero.
Alternatively, training can start from a nominal covariance matrix $V_0=S_0 D_0 S_0^T$ by using
$S=S_0\frac{\openone+\Omega \tilde H}{\openone-\Omega \tilde H}$ with $H=0$ and $D=D_0$ as initial values, in which case the above expressions hold with
$F = (C+\openone)DS^TGS_0(C+\openone)\Omega$ and $C=S_0^{-1}S$.

\section{Error analysis}%
\label{sec:Error analysis}
The distance between a trained empirical \mmd and the \textit{true} \mmd can be split in two different terms, 
due to the finite number of shots $S$ and of frequencies $T$. For fixed frequencies $\bs\omega_1,\dots,\bs\omega_T$ let 
\begin{equation}
  D_T(\rho,\sigma) = \frac 1T \sum_{t=1}^T \left| \chi_\rho(\bs \omega_t) - \chi_{\sigma}(\bs \omega_t)\right|^2,
  \label{eq:DT}
\end{equation}
and let $D_T(\rho,\mathrm{exp})$ be the empirical cost function \eqref{eq:cost train}, where $\chi_\sigma$ is replaced by $\chi_{\mathrm{exp}}$. 
We note that Eq.~\eqref{eq:DT} is the \mmd with feature map $\phi(\bs n)_t = e^{i\bs\omega_t\cdot \bs n}/\sqrt T$, namely with the 
``empirical kernel'' 
\begin{equation}
  \bar K(\bs n-\bs m) = \frac1T \sum_{t=1}^T e^{i\bs\omega_t \cdot (\bs n-\bs m)},
  \label{eq:K emp}
\end{equation}
whose formal average $K = \ave [\bar K]$  recovers the true one via Bochner's theorem $K(\bs n-\bs m) = \int d\bs \omega\, e^{i\bs \omega \cdot (\bs n-\bs m)} P(\bs \omega) $. Both kernels are positive semidefinite and equal to one for $\bs n=\bs m$, so the following result applies to both. 

\begin{lemma}\label{lemma:shots}
  Let $\phi$ be a feature map with $\|\phi(\bs n)\|\leq 1$ and let $\hat \mu = \frac1S\sum_{s=1}^S \phi(\bs n_s)$, where $\bs n_s$ are 
  independent samples from $q$. With probability at least $1-\delta$, simultaneously for all distributions $p$, 
  \begin{equation}
    \|\mu_p-\mu_q\| - \|\mu_p-\hat\mu\| \leq \Delta_S := \|\hat\mu-\mu_q\| \leq \frac{1+\sqrt{2\log(1/\delta)}}{\sqrt S},
    \label{eq:shots bound}
  \end{equation}
  and $\ave_{\mathrm{exp}}[\Delta_S^2] = (\ave_{\bs n\sim q}\|\phi(\bs n)\|^2-\|\mu_q\|^2)/S \leq 1/S$. 
\end{lemma}
\begin{proof}
  The first inequality is the triangle inequality $\|\mu_p-\mu_q\| \leq \|\mu_p-\hat\mu\| + \|\hat\mu-\mu_q\|$. 
  It holds for every $p$ and for every outcome of the experiment, so only the second inequality is probabilistic. 

  The expectation value $\ave_{\mathrm{exp}}[\Delta_S^2]$, namely the average of $\Delta_S^2$ over the outcomes $\bs n_1,\dots,\bs n_S$, 
  follows from the independence of the samples. 
  Indeed, $\hat\mu-\mu_q = \frac1S\sum_s \xi_s$, where the vectors $\xi_s = \phi(\bs n_s)-\mu_q$ are independent and have zero average, 
  so $\ave_{\mathrm{exp}}\langle \xi_s,\xi_{s'}\rangle = 0$ for $s\neq s'$ and 
  $\ave_{\mathrm{exp}}[\Delta_S^2] = \frac1{S^2}\sum_{s,s'} \ave_{\mathrm{exp}}\langle \xi_s,\xi_{s'}\rangle = \frac1S \ave_{\bs n\sim q}\|\phi(\bs n)-\mu_q\|^2$. 
  This is the expression in the statement, as $\ave_{\bs n\sim q}\|\phi(\bs n)-\mu_q\|^2 = \ave_{\bs n\sim q}\|\phi(\bs n)\|^2-\|\mu_q\|^2$, 
  and it is at most $1/S$ because $\|\phi(\bs n)\|\leq 1$. 

  For the second inequality we note that, although $\hat\mu$ is a vector, $\Delta_S = g(\bs n_1,\dots,\bs n_S)$ with 
  $g = \big\|\frac1S\sum_s \phi(\bs n_s)-\mu_q\big\|$ is a real function of the $S$ independent outcomes. 
  McDiarmid's inequality \cite{boucheron2013concentration} can then be used in its scalar form: if $g$ changes by at most $c_s$ when its $s$th argument is modified, 
  then $\mathrm{Pr}[g \geq \ave g + \epsilon] \leq e^{-2\epsilon^2/\sum_s c_s^2}$. The norm only enters in the constants $c_s$: 
  replacing $\bs n_s$ with a different outcome $\bs n_s'$ changes the vector inside the norm by $[\phi(\bs n_s')-\phi(\bs n_s)]/S$, whose norm is at most $2/S$, 
  and since $\big|\|a\|-\|b\|\big| \leq \|a-b\|$ the function $g$ changes by at most $c_s=2/S$. Therefore $\sum_s c_s^2 = 4/S$ and 
  $\mathrm{Pr}[\Delta_S \geq \ave_{\mathrm{exp}}[\Delta_S] + \epsilon] \leq e^{-S\epsilon^2/2}$. 
  This controls the fluctuations of $\Delta_S$ around its average, so we still need a bound on the average itself: 
  $\ave_{\mathrm{exp}}[\Delta_S] \leq \ave_{\mathrm{exp}}[\Delta_S^2]^{1/2} \leq S^{-1/2}$, where the first step holds because the variance of $\Delta_S$ is non-negative 
  and the second one is the expectation value computed above. 
  Choosing $\epsilon = \sqrt{2\log(1/\delta)/S}$, such that $e^{-S\epsilon^2/2}=\delta$, with probability at least $1-\delta$ we then find 
  $\Delta_S < \ave_{\mathrm{exp}}[\Delta_S] + \epsilon \leq S^{-1/2} + \sqrt{2\log(1/\delta)/S}$, 
  which is the second inequality in Eq.~\eqref{eq:shots bound} (see also \cite{gretton2012kernel}). 
\end{proof}

Let us apply this result to the empirical kernel \eqref{eq:K emp}. Its feature map has $T$ components, so the mean embeddings are simply the vectors of 
characteristic functions evaluated at the chosen frequencies, with components 
$(\mu_p)_t = \chi_\rho(\bs\omega_t)/\sqrt T$, $(\mu_q)_t = \chi_\sigma(\bs\omega_t)/\sqrt T$ and $(\hat\mu)_t = \chi_{\mathrm{exp}}(\bs\omega_t)/\sqrt T$. 
Accordingly, $\|\mu_p-\mu_q\|^2 = D_T(\rho,\sigma)$, $\|\mu_p-\hat\mu\|^2 = D_T(\rho,\mathrm{exp})$ and 
$\Delta_S^2 = \|\hat\mu-\mu_q\|^2 = D_T(\sigma,\mathrm{exp})$, namely $\Delta_S^2$ is the value of the empirical cost function when the model coincides with the target. 
The first inequality in Eq.~\eqref{eq:shots bound} then reads $\sqrt{D_T(\rho,\sigma)} \leq \sqrt{D_T(\rho,\mathrm{exp})} + \Delta_S$ and, 
taking the square and using $(x+y)^2\leq 2x^2+2y^2$, we get 
\begin{align}
  D_T(\rho,\sigma) &\leq 2 D_T(\rho,\mathrm{exp}) + 2\Delta_S^2, &
  \ave_{\mathrm{exp}}[\Delta_S^2] &= \frac1{TS}\sum_{t=1}^T \left(1-|\chi_\sigma(\bs\omega_t)|^2\right) \leq \frac 1S,
  \label{eq:shot noise}
\end{align}
where the expectation value follows from Lemma~\ref{lemma:shots} with $\|\phi(\bs n)\|^2=1$ and $\|\mu_q\|^2 = \frac1T\sum_t |\chi_\sigma(\bs\omega_t)|^2$: 
in this way we recover the shot-noise level of Eq.~\eqref{eq:shot noise level}.
The first inequality holds for any state $\rho$, even when it depends on the measurement outcomes, as the trained state does. 
The factor two is the price for this generality: for a state that is independent of the outcomes one would simply have 
$\ave_{\mathrm{exp}}[D_T(\rho,\mathrm{exp})] = D_T(\rho,\sigma) + \ave_{\mathrm{exp}}[\Delta_S^2]$, 
while the trained state can fit part of the noise. 

Eq.~\eqref{eq:shot noise} shows that the finite statistics adds a term $\mathcal O(1/S)$ to twice the trained cost, so that $D_T(\rho,\sigma)$ is $\mathcal O(1/S)$, rather than $\mathcal O(S^{-1/2})$, whenever the trained cost is itself $\mathcal O(1/S)$. 
Moreover, $\ave_{\mathrm{exp}}[\Delta_S^2]$ is the expected value of the cost function for $\rho=\sigma$, namely the shot-noise level 
against which the trained cost has to be compared. After training the cost can even decrease below this level, as part of the noise is fitted by the model. 

Let us now focus on the finite number of frequencies. If the state $\rho$ does not depend on the frequencies used in Eq.~\eqref{eq:DT}, 
e.g.~because it has been trained with a different set of frequencies as for the test frequencies of the numerical results, 
then $D_T(\rho,\sigma)$ is a Monte Carlo estimate of Eq.~\eqref{eq:mmd chi}. 

\begin{lemma}\label{lemma:freq}
  Let $\bs\omega_1,\dots,\bs\omega_T$ be independent samples from $P(\bs\omega)$ and let $\rho$ be independent of them. With probability at least $1-\delta$ 
  \begin{equation}
    \mmdm(\rho,\sigma) \leq 2 D_T(\rho,\sigma) + \frac{8\log(1/\delta)}T.
    \label{eq:freq bound}
  \end{equation}
\end{lemma}
\begin{proof}
  The function $f(\bs\omega) = |\chi_\rho(\bs\omega)-\chi_\sigma(\bs\omega)|^2 \in [0,4]$ has average $m=\mmdm(\rho,\sigma)$ and second moment $\ave_{\bs\omega}[f^2]\leq 4m$, 
  and $D_T$ is the average of $T$ independent copies of it. 
  Since $f\geq0$ and $e^{-x}\leq 1-x+x^2/2$ for $x\geq0$, for every $u>0$ we have $\ave_{\bs\omega}[e^{-uf}] \leq 1-um+2u^2m \leq e^{-um+2u^2m}$. 
  Markov's inequality for $e^{-uTD_T}$ then gives 
  $\mathrm{Pr}[D_T\leq m-\epsilon] \leq e^{uT(m-\epsilon)}\,\ave_{\bs\omega}[e^{-uf}]^T \leq e^{-uT\epsilon+2u^2Tm}$, which for $m>0$ and $u=\epsilon/(4m)$ is equal to $e^{-T\epsilon^2/(8m)}$: 
  the lower tail of an average of non-negative variables is sub-Gaussian \cite{boucheron2013concentration}. 
  Choosing $\epsilon=\sqrt{8mL/T}$ with $L=\log(1/\delta)$, with probability at least $1-\delta$ we get $m \leq D_T + \sqrt{8mL/T}$, 
  and the result follows from $\sqrt{8mL/T} \leq m/2+4L/T$. 
\end{proof}

Inserting the first inequality of Eq.~\eqref{eq:shot noise}, evaluated with the test frequencies, into Eq.~\eqref{eq:freq bound}, and bounding $\Delta_S$ via Eq.~\eqref{eq:shots bound}, we get the following 
\begin{thm}\label{thm:error}
  Let $\rho$ be any state, possibly depending on the measurement outcomes and on a set of training frequencies, and 
  let $\bs\omega_1,\dots,\bs\omega_T$ be test frequencies sampled independently from $P(\bs\omega)$, and independently of the measurement outcomes and of the training frequencies. With probability at least $1-2\delta$ 
  \begin{equation}
    \mmdm(\rho,\sigma) \leq 4 D_T(\rho,\mathrm{exp}) + \frac{4\left(1+\sqrt{2\log(1/\delta)}\right)^2}{S} + \frac{8\log(1/\delta)}T.
    \label{eq:S T bound}
  \end{equation}
  In particular, with constant probability, $\mmdm(\rho,\sigma) = \mathcal O(\epsilon)$ provided that the test cost $D_T(\rho,\mathrm{exp})$ is $\mathcal O(\epsilon)$ and 
  \begin{align}
    S &\geq \Omega\left[\frac1{\epsilon}\right], &
    T &\geq \Omega\left[\frac1{\epsilon}\right].
    \label{eq:T bound}
  \end{align}
\end{thm}
At variance with uniform bounds on the approximation of the kernel \cite{rahimi2007random}, where $T$ grows linearly with $M$ and as $\epsilon^{-2}$, 
the above result does not depend on the number of modes or photons and does not require any cut-off on the photon number. 
On the other hand, it certifies the trained state a posteriori, using frequencies that were not employed for training, and it is 
limited by the $1/T$ term, as differences between $\chi_\rho$ and $\chi_\sigma$ that are concentrated on a set of frequencies 
with probability smaller than $1/T$ cannot be detected.

\section{Numerical experiments with Borealis data}%
\label{app:Numerics}

\begin{table}[t]
  \caption{Datasets, frequencies and results. The datasets are labelled as in Fig.~\ref{fig:results} and are those of Figs.~2, 3b, 4, 3a and S15 of Ref.~\cite{madsen2022quantum}, respectively: 
    $M$ is the number of modes, $S$ the number of samples and $T$ the number of training frequencies, which is equal to the number of test frequencies. 
    $\langle\hat N\rangle$ and $\Var(\hat N)$ are the mean and the variance of the total photon number in the trained state, 
    whose symplectic eigenvalues are at least $\frac12+\eta$ and whose covariance matrix has eigenvalues in $[v_-,v_+]$. 
    The last five columns, in units of $10^{-6}$, show the shot-noise level, namely the last term of Eq.~\eqref{eq:mmd empirical} evaluated on the test frequencies, 
    and the cost function \eqref{eq:cost train} of the Borealis model and of the trained state on the training and test frequencies, as in Fig.~\ref{fig:results}(a). 
  }
  \label{tab:numerics}
  \begin{ruledtabular}
  \begin{tabular}{lccccccccccccc}
    & & & & & & & & & & \multicolumn{2}{c}{Borealis model} & \multicolumn{2}{c}{Trained state} \\
    Dataset & $M$ & $S$ & $T$ & $\langle\hat N\rangle$ & $\Var(\hat N)$ & $\eta$ & $v_-$ & $v_+$ & Shot noise & train & test & train & test \\
    \colrule
%    16   & 16  & \lb{$8.4\times10^7$} & $10^3$         & 5.78 & 11.6 & 0.086 & 0.255 & 1.77  & 0.0080 & 461 & 478 & 0.99 & 1.63 \\
%    72   & 72  & \lb{$1.0\times10^6$} & $10^4$         & 22.4 & 41.7 & 0.104 & 0.331 & 1.49  & 0.70   & 487 & 487 & 1.06 & 1.46 \\
%    216h & 216 & \lb{$1.0\times10^6$} & $8\times 10^4$ & 124  & 314  & 0.115 & 0.265 & 2.46  & 0.70   & 349 & 349 & 1.04 & 1.29 \\
%    216l & 216 & \lb{$1.0\times10^6$} & $8\times 10^4$ & 21.1 & 32.2 & 0.028 & 0.325 & 0.989 & 0.73   & 130 & 130 & 0.21 & 0.26 \\
%    288  & 288 & \lb{$1.1\times10^6$} & $10^5$         & 143  & 343  & 0.104 & 0.249 & 2.33  & 0.65   & 751 & 751 & 1.70 & 1.91 \\
%
% rows of Table I (costs in units of 1e-6):
16 & 16 & $8.41\times 10^{7}$ & $10^{3}$ & 5.78 & 11.6 & 0.086 & 0.255 & 1.77 & 0.0080 & 461 & 478 & 0.99 & 1.63 \\
72 & 72 & $1.04\times 10^{6}$ & $10^{4}$ & 22.4 & 41.7 & 0.104 & 0.331 & 1.49 & 0.70 & 487 & 487 & 1.06 & 1.46 \\
216h & 216 & $1.03\times 10^{6}$ & $8\times 10^{4}$ & 124 & 314 & 0.115 & 0.265 & 2.46 & 0.70 & 349 & 349 & 1.04 & 1.29 \\
216l & 216 & $1.04\times 10^{6}$ & $8\times 10^{4}$ & 21.1 & 32.2 & 0.028 & 0.325 & 0.989 & 0.73 & 130 & 130 & 0.21 & 0.26 \\
288 & 288 & $1.11\times 10^{6}$ & $10^{5}$ & 143 & 343 & 0.104 & 0.249 & 2.33 & 0.65 & 751 & 751 & 1.70 & 1.91 \\
  \end{tabular}
  \end{ruledtabular}
\end{table}

We use the samples released with Ref.~\cite{madsen2022quantum} for the five experiments listed in Table~\ref{tab:numerics}. 
Each sample $\bs n_s$ contains the photon numbers detected in the $M$ time-bin modes, and all the samples of each dataset are used. 
The Borealis model is the Gaussian state with no displacement that is defined by the squeezing parameters $\bs r$ and by the transfer matrix $\Lambda$ 
released with each dataset, where the latter includes the losses. Its covariance matrix, computed with the code of Ref.~\cite{liu_2023_7992736}, is 
\begin{equation}
  V = X\,\frac{e^{2\bs r}\oplus e^{-2\bs r}}{2}\,X^T+\frac{\openone-XX^T}{2},
  \qquad
  X=\begin{pmatrix}\Re\Lambda & \Im\Lambda\\ -\Im\Lambda & \Re\Lambda\end{pmatrix},
  \label{eq:borealis model}
\end{equation}
where the quadratures are ordered as $(x_1,\dots,x_M,p_1,\dots,p_M)$ and $e^{\pm2\bs r}$ are diagonal matrices: 
the first term describes the squeezed vacua after the lossy interferometer and the second one the vacuum noise due to the losses. 
The opposite sign of $\Im\Lambda$ gives the complex conjugate state, which has the same photon-number distribution (Appendix~\ref{app:trainability}). 

For each dataset we draw $T$ training frequencies and $T$ test frequencies, all independent, whose components are independent Gaussian variables 
with zero mean and variance $2/\lambda^2$. The bandwidth is $\lambda^2=\Var(\hat N)$, as discussed in the main text, 
with $\Var(\hat N)$ obtained from the samples; the bandwidths of the training frequencies differ by at most $5\%$ from the values of the trained states in Table~\ref{tab:numerics}. 
Strictly speaking, the bounds of Appendix~\ref{sec:Error analysis} assume frequencies that are independent of the samples, while here they depend on them through the bandwidth. 
This dependence only involves one parameter, whose relative statistical error is of the order of $10^{-3}$, and it can be removed by estimating $\Var(\hat N)$ from a small subset of the samples that is not used afterwards, 
or by restricting the bandwidth to a discrete set of values and taking a union bound over them in Lemma~\ref{lemma:shots}. 
In all cases $T\geq M^2$, the minimum number of frequencies required for identifiability (Appendix~\ref{app:trainability}). 
With this bandwidth the characteristic function does not concentrate: for the trained states $\ave_{\bs\omega}|\chi_\rho(\bs\omega)|\simeq 0.5$ in all the datasets, 
to be compared with the lower bound $e^{-1}$ of Eq.~\eqref{eq:chi lower ave}. 
On the other hand, the real part of $\chi_\rho(\bs\omega)$ is negative for $1$--$2\%$ of the frequencies of the two brightest datasets, 
for which the principal square root of the determinant in Eq.~\eqref{eq:chi gaussian} would have the wrong sign: 
all the characteristic functions are evaluated via Lemma~\ref{lemma:branch}. 
The empirical characteristic function \eqref{eq:chi exp} is computed once, from all the samples, for both sets of frequencies. 

The trainable state is parametrized as in Appendix~\ref{app:trainability}, namely $V_\rho=SDS^T$ with $S=S_0\frac{\openone+\Omega \tilde H}{\openone-\Omega \tilde H}$ 
and $D$ diagonal with elements $\frac12+e^{h_i}$, which amounts to $2M^2+2M$ real parameters. 
Two starting points have been tested, with comparable results: 
(i) quasi-diagonal states, with $h_j$ fitted from the first moments $\langle n_j\rangle$, $S_0=\openone$ and small random $\tilde H_{ij}$, and (ii) the Borealis model, which converges more quickly, where 
$S_0$ and the initial $D$ are given by the Williamson decomposition of the covariance matrix \eqref{eq:borealis model}, and $H=0$. 
The cost function \eqref{eq:cost train} is minimized with the Levenberg-Marquardt algorithm. 
%, applied to the real and imaginary parts of the $T$ residuals $\chi_\rho(\bs\omega_t)-\chi_{\mathrm{exp}}(\bs\omega_t)$, whose Jacobian follows from Eq.~\eqref{eq:dchi} as for the gradient \eqref{eq:grad mmd empirical}. The damping of the algorithm takes care of the directions along which the cost function is flat (Appendix~\ref{app:trainability}), and the iterations are stopped when the cost function no longer decreases appreciably \lb{[LB: check, in particular the algorithm used for 216 and 288 modes]}. 
When starting from quasi-diagonal states, a few L-BFGS iterations were used to explore the cost function, before switching to the more costly Levenberg-Marquardt algorithm to increase the precision. 

Table~\ref{tab:numerics} reports the values of the cost function shown in Fig.~\ref{fig:results}(a). 
For the Borealis model the cost is between $2\times10^2$ and $6\times10^4$ times the shot-noise level. 
Training reduces it by a factor between 270 and 620: on the test frequencies the trained cost is then within a factor of three of the shot-noise level 
for the 72, 216h and 288 datasets, and below it for the low-brightness dataset 216l. 
The cost can decrease below the shot-noise level because part of the noise is fitted by the model, and this also happens on the test frequencies, 
since $\chi_{\mathrm{exp}}$ is obtained from the same samples for both sets: 
the test frequencies probe the dependence on the choice of the frequencies, while the effect of the finite number of samples is bounded by Eq.~\eqref{eq:shot noise}. 
For the 16-mode dataset the number of samples is almost two orders of magnitude larger and the shot-noise level correspondingly smaller, 
while the trained cost is still of the order of $10^{-6}$, namely about two hundred times larger on the test frequencies. 
With this larger sample size the trained cost is no longer limited by the shot noise: it signals either an incomplete optimization or deviations of the data from a single Gaussian state, 
which would be of the same order as the shot-noise level of the other datasets. 
% [astra_num.jl: |pseudo-variance|/variance = 0.27 (0.22-0.33) for 216h; quantiles of |chi_exp - chi_sigma| change by at most 1.6%, bin fractions by at most 0.0035 (maximum 0.124)]
Finally, the distribution expected from shot noise in Fig.~\ref{fig:ndiff}(a) is drawn for a circular complex Gaussian noise. 
The noise also has a pseudo-variance $[\chi_\sigma(2\bs\omega)-\chi_\sigma(\bs\omega)^2]/S$, whose modulus is about a quarter of the variance for this dataset, 
but including it shifts the quantiles of that distribution by less than $2\%$. 
% for 16-mode data: the values of $\chi_{\mathrm{exp}}$ obtained from the first and from the second half of the samples differ by much more than the shot noise, and training on each half separately gives the same residual cost, $1.2\times10^{-6}$ and $1.3\times10^{-6}$. Hence the samples are not identically distributed, e.g.~because of slow drifts of the experimental parameters during the acquisition.

Finally, Table~\ref{tab:numerics} shows the properties of the trained states that enter the bounds of Appendix~\ref{app:tv}: 
%All the trained states are mixed, with $\eta$ between $0.03$ and $0.11$, and the extremal eigenvalues of their covariance matrices correspond to a squeezing of at most $3.0$~dB below the vacuum noise and to a noise of at most $6.9$~dB above it. Accordingly, 
the constants of Lemmas~\ref{lemma:tv cov} and~\ref{lemma:mmd cov} are $c_F<10$ and $1/v_-<4.1$ for all the datasets. 

\section{Total variation distance}%
\label{app:tv}

We study when a small MMD implies a small total variation distance
$\TV(p,q)=\frac12\sum_{\bs n}|p(\bs n)-q(\bs n)|$ between the two GBS distributions.
For arbitrary distributions only $\textrm{MMD}(p,q)\leq 2\,\TV(p,q)$ holds in general, as $\|\phi(\bs n)\|=1$, while a small MMD
does not provide any guarantee on the total variation distance \cite{crognaletti2026train}.
Here we show that when both states are Gaussian a converse holds locally, with explicit constants that
do not depend on the size of the support.

Throughout this appendix $\rho$ and $\sigma$ are Gaussian states with no displacement and covariance matrices $V_\rho$ and $V_\sigma$,
with quadratures ordered as $(x_1,\dots,x_M,p_1,\dots,p_M)$, and $\|\cdot\|_2$ is the Frobenius norm.
As discussed in Appendix~\ref{app:trainability}, the photon-number distribution has a \textit{gauge} freedom.
For $\bs\theta\in[0,2\pi)^M$ the phase rotation $U_{\bs\theta}=e^{i\bs\theta\cdot\hat{\bs n}}$
acts on covariance matrices as $V_\sigma\mapsto R_{\bs\theta}V_\sigma R_{\bs\theta}^T$, and the complex conjugation $\sigma\mapsto\sigma^*$ in the Fock basis as $V_\sigma\mapsto ZV_\sigma Z$, where
\begin{align}
  R_{\bs\theta} &= \begin{pmatrix}\cos\bs\theta & -\sin\bs\theta\\ \sin\bs\theta & \cos\bs\theta\end{pmatrix}, &
  Z &= \begin{pmatrix} \openone & 0 \\ 0 & -\openone\end{pmatrix},
\end{align}
$\cos\bs\theta$ and $\sin\bs\theta$ are the diagonal matrices with entries $\cos\theta_j$ and $\sin\theta_j$, and neither transformation changes $q(\bs n)$. We call
$[V_\sigma]=\{R_{\bs\theta}Z^sV_\sigma Z^sR_{\bs\theta}^T: \bs\theta\in[0,2\pi)^M, s\in\{0,1\}\}$ the gauge orbit of $V_\sigma$,
$\tang(V_\sigma)=\mathrm{span}\{A_jV_\sigma-V_\sigma A_j\}_{j=1}^M$ its tangent space at $V_\sigma$, with $A_j=\partial_{\theta_j}R_{\bs\theta}|_{\bs\theta=0}$, and
\begin{equation}
  \dist(V_\rho,V_\sigma)=\min_{V'\in[V_\sigma]}\|V_\rho-V'\|_2,
\end{equation}
which is symmetric in $V_\rho$ and $V_\sigma$ and vanishes if and only if $V_\rho\in[V_\sigma]$.

\begin{lemma}[Gauge]\label{lemma:gauge}
  Let $\Phi(\rho)=\int\frac{d\bs\theta}{(2\pi)^M}U_{\bs\theta}\rho U_{\bs\theta}^\dagger=\sum_{\bs n}p(\bs n)\ket{\bs n}\bra{\bs n}$. Then
  \begin{equation}
    \TV(p,q)=\frac12\left\|\Phi(\rho)-\Phi(\sigma)\right\|_1\leq \frac12\left\|\rho-\sigma'\right\|_1
    \label{eq:tv gauge}
  \end{equation}
  for every $\sigma'\in\{U_{\bs\theta}\sigma U_{\bs\theta}^\dagger,\;U_{\bs\theta}\sigma^* U_{\bs\theta}^\dagger\}$, namely for every Gaussian state with covariance matrix in $[V_\sigma]$.
\end{lemma}
\begin{proof}
  $\Phi(\rho)$ and $\Phi(\sigma)$ are diagonal in the Fock basis with eigenvalues $p(\bs n)$ and $q(\bs n)$, which gives the equality.
  Moreover $\Phi(U_{\bs\theta}\sigma U_{\bs\theta}^\dagger)=\Phi(\sigma)$ and $\Phi(\sigma^*)=\Phi(\sigma)$, since $\bra{\bs n}\sigma^*\ket{\bs n}=q(\bs n)$,
  so $\Phi(\sigma')=\Phi(\sigma)$. The inequality then follows from the contractivity of the trace norm under the channel $\Phi$ \cite{watrous2018theory}.
\end{proof}

Following the notation of Ref.~\cite{banchi2015quantum} we define, for a covariance matrix $V$ and a symmetric matrix $\delta V$,
\begin{equation}
  \qfi_V[\delta V]=2\Tr\left[\delta V\,(4L_V+L_\Omega)^{-1}\delta V\right], \qquad L_AX=AXA,
  \label{eq:qfi}
\end{equation}
which is the quantum Fisher information of the family of Gaussian states with covariance matrix $V+t\,\delta V$ at $t=0$:
for Gaussian states with symplectic eigenvalues larger than $1/2$, the Bures distance $d_B(\rho,\sigma)^2=2(1-\sqrt{F(\rho,\sigma)})$
satisfies $d_B(\rho_V,\rho_{V+t\delta V})^2=\frac{t^2}4\qfi_V[\delta V]+o(t^2)$ \cite{banchi2015quantum,monras2013phase,safranek2015quantum},
where $\rho_V$ is the Gaussian state with covariance matrix $V$ and $F$ is the fidelity.

\begin{lemma}[Total variation and covariance matrices]\label{lemma:tv cov}
  Let the symplectic eigenvalues of $V_\rho$ and $V_\sigma$ be at least $\frac12+\eta$ with $\eta>0$, and let $0<v_-\leq v_+$ be such that the eigenvalues of $V_\rho$ and $V_\sigma$ lie in $[v_-,v_+]$.
  For every $V'\in[V_\sigma]$, with $\delta V=V_\rho-V'$ and $V_s=V'+s\,\delta V = s V_\rho + (1-s)V'$,
  \begin{equation}
    \TV(p,q)\leq \frac12\int_0^1 ds\,\sqrt{\qfi_{V_s}[\delta V]}\leq c_F\,\|\delta V\|_2, \qquad c_F=\frac{v_+}{2v_-\sqrt{2\eta(1+\eta)}}.
    \label{eq:tv cov}
  \end{equation}
  In particular $\TV(p,q)\leq c_F\,\dist(V_\rho,V_\sigma)$.
\end{lemma}
\begin{proof}
  Let $\sigma'$ be the Gaussian state with covariance matrix $V'$. From Lemma~\ref{lemma:gauge} and the Fuchs-van de Graaf inequality \cite{fuchs1999cryptographic},
  $\TV(p,q)\leq\frac12\|\rho-\sigma'\|_1\leq\sqrt{1-F(\rho,\sigma')}\leq d_B(\rho,\sigma')$, where the last step uses $1-F=(1-\sqrt F)(1+\sqrt F)\leq 2(1-\sqrt F)$.

  A matrix $V$ has symplectic eigenvalues at least $\frac12+\eta$ if and only if $V+i(\frac12+\eta)\Omega\geq0$. 
  This condition is preserved by $R_{\bs\theta}$, as $R_{\bs\theta}\Omega R_{\bs\theta}^T=\Omega$, and by $Z$: since $Z\Omega Z=-\Omega$ we get $ZVZ-i(\frac12+\eta)\Omega\geq0$, 
  and the complex conjugate of a positive semidefinite matrix is positive semidefinite, namely $ZVZ+i(\frac12+\eta)\Omega\geq0$. 
  Hence it holds for $V'$, which moreover has the same eigenvalues as $V_\sigma$. 
  Since $V_s=V'+s\,\delta V = sV_\rho+(1-s)V'$ is a convex combination of $V_\rho$ and $V'$, and both the above condition and 
  $v_-\openone\leq V\leq v_+\openone$ are convex, all the matrices $V_s$ with $s\in[0,1]$ are covariance matrices with symplectic eigenvalues 
  at least $\frac12+\eta$ and eigenvalues in $[v_-,v_+]$. 
  Let $\rho_s$ be the Gaussian state with covariance matrix $V_s$. The Bures distance is bounded by the Bures angle $A=\arccos\sqrt F$, 
  as $d_B=2\sin(A/2)\leq A$, and the latter is the geodesic distance of the Bures metric, whose line element along the curve $s\mapsto\rho_s$ is 
  $ds_B=\frac12\sqrt{\qfi_{V_s}[\delta V]}\,ds$ \cite{braunstein1994statistical,bengtsson2017geometry}. 
  Hence $d_B(\rho_0,\rho_1)\leq A(\rho_0,\rho_1)$ is bounded by the length of this curve, which is the first inequality in Eq.~\eqref{eq:tv cov}.

%  A matrix $V$ has symplectic eigenvalues at least $\frac12+\eta$ if and only if $V+i(\frac12+\eta)\Omega\geq0$, which is a convex condition that is preserved by $R_{\bs\theta}$ and $Z$, as $R_{\bs\theta}\Omega R_{\bs\theta}^T=\Omega$ and $Z\Omega Z=-\Omega$. Therefore all the matrices $V_s$ are covariance matrices with symplectic eigenvalues at least $\frac12+\eta$ and, since $V'$ has the same eigenvalues of $V_\sigma$, with eigenvalues in $[v_-,v_+]$. Let $\rho_s$ be the Gaussian state with covariance matrix $V_s$. The fidelity between Gaussian states is a smooth function of their covariance matrices in this set, so $d_B(\rho_s,\rho_{s+h})=\frac h2\sqrt{\qfi_{V_s}[\delta V]}+o(h)$ uniformly in $s\in[0,1]$. The first inequality in Eq.~\eqref{eq:tv cov} then follows from the triangle inequality $d_B(\rho_0,\rho_1)\leq\sum_i d_B(\rho_{s_i},\rho_{s_{i+1}})$ over finer and finer partitions of $[0,1]$.

  For the second inequality we write $V_s=SDS^T$ in Williamson form, with $S$ symplectic and $D$ diagonal with the symplectic eigenvalues. Since $S\Omega S^T=\Omega$,
  \begin{equation}
    4V_s\otimes V_s-\Omega\otimes\Omega=(S\otimes S)(4D\otimes D-\Omega\otimes\Omega)(S\otimes S)^T\geq 4\eta(1+\eta)\,SS^T\otimes SS^T\geq 4\eta(1+\eta)\frac{v_-^2}{v_+^2}\,\openone\otimes\openone,
  \end{equation}
  where we used that $\Omega\otimes\Omega$ is symmetric with eigenvalues $\pm1$ and that $V_s\leq v_+\,SS^T$, as the symplectic eigenvalues are not larger than $v_+$. Hence $SS^T \geq V_s/v_+ \geq v_-/v_+ \openone$. 
  The matrix on the left represents $4L_{V_s}+L_\Omega$ on vectorized matrices, so $\qfi_{V_s}[\delta V]\leq 4c_F^2\|\delta V\|_2^2$.
\end{proof}

We now bound the covariance matrices via the cost function. For fixed frequencies $\bs\omega_1,\dots,\bs\omega_T$ let $D_T$ be as in Eq.~\eqref{eq:DT} and,
for a covariance matrix $V$ with characteristic function $\chi_V$, let
$\Gamma_t(V)=-\frac12\chi_V(\bs\omega_t)\left(\openone+(\openone-W_t)(V-\openone/2)\right)^{-1}(\openone-W_t)$ be the gradient of $\chi_V(\bs\omega_t)$ with respect to the covariance matrix, Eq.~\eqref{eq:dchi},
where $W_t$ is the $W$ matrix constructed with vector $\bs\omega_t$. We define
\begin{align}
  g_V[\delta V]&=\frac1T\sum_{t=1}^T\left|\Tr[\Gamma_t(V)\delta V]\right|^2, &
  \gamma(V)&=\min\left\{g_V[\delta V]:\ \delta V=\delta V^T\in\mathbb R^{2M\times 2M},\ \|\delta V\|_2=1,\ \delta V\perp\tang(V)\right\}.
  \label{eq:gamma}
\end{align}
The quadratic form $g_V$ vanishes on $\tang(V)$, because the characteristic function is gauge invariant, and $\gamma(V)$ is constant on the orbit $[V]$.
We have $\gamma(V)>0$ if and only if the differential of the map $V\mapsto\{\chi_V(\bs\omega_t)\}$ is injective on the real symmetric matrices orthogonal to $\tang(V)$, which requires $T\geq M^2$. 
This is sufficient for the chosen frequencies to identify the state locally, up to the gauge, but it is not necessary: for a single-mode thermal state $\gamma=0$, as $\Gamma_t(V)\propto\openone$, although the state is identified by the terms of second order.
All the results below hold unchanged for the true \mmd of Eq.~\eqref{eq:mmd chi}, by replacing the average over $t$ with the average over $P(\bs\omega)$.

\begin{lemma}[Cost function and covariance matrices]\label{lemma:mmd cov}
  Let the eigenvalues of $V_\rho$ and $V_\sigma$ be at least $v_->0$ and let $\delta V=V_\rho-V'$, where $V'\in[V_\sigma]$ is such that $\|\delta V\|_2=\dist(V_\rho,V_\sigma)$. Then
  \begin{equation}
    \sqrt{D_T(\rho,\sigma)}\geq\left(\sqrt{\gamma(V_\sigma)}-\frac{M+1}{4v_-^2}\|\delta V\|_2\right)\|\delta V\|_2.
    \label{eq:mmd cov}
  \end{equation}
  The same holds with $\gamma(V_\rho)$ in place of $\gamma(V_\sigma)$.
\end{lemma}
\begin{proof}
  The idea is to expand the characteristic functions to first order along the segment that joins $V'$ to $V_\rho$: 
  the first-order term is bounded from below via $\gamma$, and the remainder is bounded from above via the second derivative. 

  \emph{Choice of the gauge.} Let $\sigma'$ be the Gaussian state with covariance matrix $V'\in[V_\sigma]$. It has the same photon-number distribution as $\sigma$, 
  and thus the same characteristic function, so $D_T(\rho,\sigma)=D_T(\rho,\sigma')$ and we can replace $V_\sigma$ with $V'$. 
  Moreover, since $V'$ minimizes the distance from $V_\rho$ along the orbit, the function $\|V_\rho-R_{\bs\theta}V'R_{\bs\theta}^T\|_2^2$ has its minimum at $\bs\theta=0$, 
  where its derivative with respect to each $\theta_j$ must vanish. As $\partial_{\theta_j}(R_{\bs\theta}V'R_{\bs\theta}^T)=A_jV'-V'A_j$ at $\bs\theta=0$, because $A_j^T=-A_j$, 
  this derivative is $-2\Tr[\delta V(A_jV'-V'A_j)]$. Hence $\Tr[\delta V(A_jV'-V'A_j)]=0$ for all $j$, namely $\delta V\perp\tang(V')$. 

  \emph{Derivatives along the segment.} Let $V_s=V'+s\,\delta V=(1-s)V'+sV_\rho$ with $s\in[0,1]$. Both $V'$ and $V_\rho$ are covariance matrices with eigenvalues not smaller than $v_-$, 
  as $V'$ has the same eigenvalues as $V_\sigma$, and so is their convex combination $V_s$. 
  We fix a frequency $\bs\omega_t$ and call $\chi_s$ the characteristic function at $\bs\omega_t$ of the Gaussian state with covariance matrix $V_s$, 
  so that $\chi_0=\chi_\sigma(\bs\omega_t)$ and $\chi_1=\chi_\rho(\bs\omega_t)$. With $K_s=\left(\openone+(\openone-W_t)(V_s-\openone/2)\right)^{-1}(\openone-W_t)$, Eq.~\eqref{eq:dchi} gives 
  \begin{equation}
    \frac{d\chi_s}{ds}=-\frac12\chi_s\Tr[K_s\delta V], \qquad \frac{d\chi_s}{ds}\Big|_{s=0}=\Tr[\Gamma_t(V')\delta V],
    \label{eq:dchi s}
  \end{equation}
  where the second equality is the definition of $\Gamma_t$. The derivative of the inverse of a matrix, $\frac{d}{ds}X^{-1}=-X^{-1}\frac{dX}{ds}X^{-1}$, 
  gives $\frac{d}{ds}K_s=-K_s\delta VK_s$, so differentiating Eq.~\eqref{eq:dchi s} once more we get 
  \begin{equation}
    \frac{d^2\chi_s}{ds^2}=\chi_s\left(\frac14\Tr[K_s\delta V]^2+\frac12\Tr[K_s\delta V K_s\delta V]\right).
    \label{eq:d2chi s}
  \end{equation}

  \emph{Bound on the second derivative.} We use $|\chi_s|\leq1$, which holds for the characteristic function of any state, and the following inequalities between 
  the Frobenius norm and the operator norm $\|\cdot\|_\infty$ of $2M\times2M$ matrices: 
  $|\Tr[XY]|\leq\|X\|_2\|Y\|_2$, $\|XY\|_2\leq\|X\|_\infty\|Y\|_2$ and $\|X\|_2\leq\sqrt{2M}\|X\|_\infty$. 
  They give $|\Tr[K_s\delta V]|\leq\sqrt{2M}\|K_s\|_\infty\|\delta V\|_2$ and $|\Tr[K_s\delta VK_s\delta V]|\leq\|K_s\delta V\|_2^2\leq\|K_s\|_\infty^2\|\delta V\|_2^2$, 
  so from Eq.~\eqref{eq:d2chi s} 
  \begin{equation}
    \left|\frac{d^2\chi_s}{ds^2}\right|\leq\left(\frac{2M}4+\frac12\right)\|K_s\|_\infty^2\|\delta V\|_2^2=\frac{M+1}2\|K_s\|_\infty^2\|\delta V\|_2^2.
    \label{eq:d2chi bound}
  \end{equation}
  We now show that $\|K_s\|_\infty\leq1/v_-$. If all the components of $\bs\omega_t$ are different from zero then, as in Appendix~\ref{app:trainability}, 
  $K_s=\left[(\openone-W_t)^{-1}+V_s-\openone/2\right]^{-1}=(V_s+iC_t)^{-1}$, where $C_t$ is the real diagonal matrix with entries $\frac12\cot(\omega_{t,j}/2)$ on both quadratures of mode $j$, 
  namely the matrix $K$ of Appendix~\ref{app:Photon Number Characteristic Function}. 
  For every complex vector $\bs x$ the number $\bs x^\dagger C_t\bs x$ is real, so 
  $\|(V_s+iC_t)\bs x\|\,\|\bs x\|\geq|\bs x^\dagger(V_s+iC_t)\bs x|\geq\Re[\bs x^\dagger(V_s+iC_t)\bs x]=\bs x^\dagger V_s\bs x\geq v_-\|\bs x\|^2$. 
  Hence $\|(V_s+iC_t)\bs x\|\geq v_-\|\bs x\|$ for all $\bs x$, namely $\|K_s\|_\infty\leq1/v_-$. 
  Since $K_s$ is a continuous function of $\bs\omega_t$, the same bound holds when some components vanish, 
  and thus $\|K_s\|_\infty\leq1/v_-$ for all $s\in[0,1]$ and for all the frequencies. 

  \emph{Taylor expansion.} Taylor's theorem with the remainder in integral form, which also holds for complex functions, reads 
  $\chi_1=\chi_0+\frac{d\chi_s}{ds}\big|_{s=0}+r_t$ with $r_t=\int_0^1ds\,(1-s)\frac{d^2\chi_s}{ds^2}$. 
  Using Eqs.~\eqref{eq:dchi s} and~\eqref{eq:d2chi bound}, with $\|K_s\|_\infty\leq1/v_-$ and $\int_0^1ds\,(1-s)=\frac12$, we get 
  \begin{equation}
    \chi_\rho(\bs\omega_t)-\chi_\sigma(\bs\omega_t)=\Tr[\Gamma_t(V')\delta V]+r_t, \qquad |r_t|\leq\frac{M+1}{4v_-^2}\|\delta V\|_2^2.
    \label{eq:taylor chi}
  \end{equation}

  \emph{Conclusion.} Eq.~\eqref{eq:taylor chi} holds for each of the $T$ frequencies. By Eq.~\eqref{eq:DT}, $\sqrt{D_T(\rho,\sigma)}$ is the norm of the vector with components 
  $[\chi_\rho(\bs\omega_t)-\chi_\sigma(\bs\omega_t)]/\sqrt T$ and, by Eq.~\eqref{eq:gamma}, $\sqrt{g_{V'}[\delta V]}$ is the norm of the vector with components 
  $\Tr[\Gamma_t(V')\delta V]/\sqrt T$. Their difference has components $r_t/\sqrt T$ and norm at most $\max_t|r_t|$, so the triangle inequality gives 
  $\sqrt{D_T(\rho,\sigma)}\geq\sqrt{g_{V'}[\delta V]}-\max_t|r_t|$. 
  Finally, $g_{V'}[\delta V]\geq\gamma(V')\|\delta V\|_2^2$ by the definition \eqref{eq:gamma} of $\gamma$, because $g_{V'}$ is quadratic in $\delta V$ and $\delta V\perp\tang(V')$, 
  and $\gamma(V')=\gamma(V_\sigma)$ because $\gamma$ is constant on the orbit. Inserting these bounds and that of Eq.~\eqref{eq:taylor chi} we obtain Eq.~\eqref{eq:mmd cov}. 
  The statement with $\gamma(V_\rho)$ follows in the same way by expanding around $s=1$ rather than $s=0$. 
  Indeed, Taylor's theorem also gives $\chi_0=\chi_1-\frac{d\chi_s}{ds}\big|_{s=1}+r'_t$ with $r'_t=\int_0^1ds\,s\,\frac{d^2\chi_s}{ds^2}$, which satisfies the same bound as $r_t$, 
  and $\frac{d\chi_s}{ds}\big|_{s=1}=\Tr[\Gamma_t(V_\rho)\delta V]$ by Eq.~\eqref{eq:dchi s}, so that $\sqrt{D_T(\rho,\sigma)}\geq\sqrt{g_{V_\rho}[\delta V]}-\max_t|r'_t|$. 
  Moreover $\delta V\perp\tang(V_\rho)$, because $A_jV_\rho-V_\rho A_j=(A_jV'-V'A_j)+(A_j\delta V-\delta VA_j)$ and $\Tr[\delta V(A_j\delta V-\delta VA_j)]=0$ by the cyclic property of the trace, 
  and hence $g_{V_\rho}[\delta V]\geq\gamma(V_\rho)\|\delta V\|_2^2$. 
\end{proof}

\begin{thm}\label{thm:tv}
  Let the symplectic eigenvalues of $V_\rho$ and $V_\sigma$ be at least $\frac12+\eta$ with $\eta>0$ and their eigenvalues lie in $[v_-,v_+]$ with $v_->0$, and let $\gamma$ be either $\gamma(V_\rho)$ or $\gamma(V_\sigma)$, assumed to be strictly positive. If
  \begin{equation}
    \dist(V_\rho,V_\sigma)\leq r_0:=\frac{2v_-^2\sqrt\gamma}{M+1},
  \end{equation}
  then
  \begin{equation}
    \TV(p,q)\leq\frac{2c_F}{\sqrt\gamma}\sqrt{D_T(\rho,\sigma)}.
    \label{eq:tv mmd}
  \end{equation}
  Moreover, with probability at least $1-\delta$ over the $S$ measurement outcomes, for all such states $\rho$ simultaneously
  \begin{equation}
    \TV(p,q)\leq\frac{2c_F}{\sqrt\gamma}\left(\sqrt{D_T(\rho,\mathrm{exp})}+\frac{1+\sqrt{2\log(1/\delta)}}{\sqrt S}\right).
    \label{eq:tv mmd exp}
  \end{equation}
\end{thm}
\begin{proof}
  If $\|\delta V\|_2=\dist(V_\rho,V_\sigma)\leq r_0$ then the bracket in Eq.~\eqref{eq:mmd cov} is at least $\sqrt\gamma/2$, so $\dist(V_\rho,V_\sigma)\leq2\sqrt{D_T(\rho,\sigma)/\gamma}$,
  and Eq.~\eqref{eq:tv mmd} follows from Lemma~\ref{lemma:tv cov}. Eq.~\eqref{eq:tv mmd exp} follows from Lemma~\ref{lemma:shots},
  which gives $\sqrt{D_T(\rho,\sigma)}\leq\sqrt{D_T(\rho,\mathrm{exp})}+\Delta_S$ for all $\rho$.
\end{proof}

In the main text we call $c_\gamma=2c_F/\sqrt\gamma$ the constant in Eq.~\eqref{eq:tv mmd}. 
When $\gamma=\gamma(V_\rho)$ is evaluated on the trained state, all the quantities in Eq.~\eqref{eq:tv mmd exp} can be computed classically. What cannot be checked from the data are
the assumptions on the target state, namely the bounds on its spectrum and the condition $\dist(V_\rho,V_\sigma)\leq r_0$. The constant $c_F$ is polynomial in $v_+$, $1/v_-$ and $1/\eta$, and neither $c_F$ nor $r_0$ depends on the size of the support of the distributions.
For fixed bounds on the spectrum, the constant in Eq.~\eqref{eq:tv mmd} depends on the number of modes only through $\gamma$, namely through how well the chosen frequencies identify the state,
while $r_0$ also contains the explicit factor $1/(M+1)$.
The partial transpositions of Appendix~\ref{app:trainability} that map $V_\sigma$ into a covariance matrix with symplectic eigenvalues at least $\frac12+\eta$
can be added to the orbit $[V_\sigma]$, as the corresponding Gaussian states have the same characteristic function and hence the same photon-number distribution: 
this can only decrease $\dist(V_\rho,V_\sigma)$, which in general is then no longer symmetric, and all the above results hold unchanged, as their proofs do not use this symmetry.

The dependence on the choice of the frequencies is also entirely in $\gamma$. Since $\Gamma_t(V_\sigma)$ is proportional to $\chi_\sigma(\bs\omega_t)$,
from $|\Tr[\Gamma_t(V_\sigma)\delta V]|\leq\frac12|\chi_\sigma(\bs\omega_t)|\sqrt{2M}\,\|\delta V\|_2/v_-$, from the bound on $\|K_s\|_\infty$ in the proof of Lemma~\ref{lemma:mmd cov}, we get
\begin{equation}
  \gamma(V_\sigma)\leq\frac{M}{2v_-^2}\,\frac1T\sum_{t=1}^T|\chi_\sigma(\bs\omega_t)|^2.
  \label{eq:gamma upper}
\end{equation}
Therefore, frequencies for which the characteristic function is small result in a small $\gamma$, namely in a large constant in Eq.~\eqref{eq:tv mmd} and in a small radius $r_0$.
When the frequencies are sampled from $P(\bs\omega)$, the expectation of the average in Eq.~\eqref{eq:gamma upper} is $\ave_{\bs\omega}|\chi_\sigma(\bs\omega)|^2=\mathcal K(q,q)$, which is also its value for the true \mmd. 
For frequencies that are uniformly distributed in $[-\pi,\pi]^M$ this is the collision probability $\sum_{\bs n}q(\bs n)^2$:
for the true \mmd the constant in Eq.~\eqref{eq:tv mmd} is then at least $2c_Fv_-\sqrt{2/M}\,[\sum_{\bs n}q(\bs n)^2]^{-1/2}$, and thus, for fixed bounds on the spectrum, it grows exponentially with the number of modes whenever the collision probability is exponentially small,
in agreement with the concentration of the characteristic function discussed in Appendix~\ref{app:lower}. In that regime Theorem~\ref{thm:tv} gives no information,
and the cost function itself, which is at most the sum of the collision probabilities of the two distributions, is resolved above its shot-noise level only with a number of shots that is inversely proportional to them.
For the Gaussian kernel with $\lambda^2=\Var(\hat N)$, instead, $\mathcal K(q,q)\geq(\ave_{\bs\omega}|\chi_\sigma(\bs\omega)|)^2\geq e^{-2}$ by Eq.~\eqref{eq:chi lower ave}, and this particular obstruction is absent. 

Eq.~\eqref{eq:gamma upper} only bounds $\gamma$ from above: $\gamma$ is the sensitivity of the characteristic function along the least identifiable direction, and it can be much smaller than the right-hand side. 
For instance, $\gamma(V)=0$ if $V$ describes a product state of two groups of modes: $\Gamma_t(V)$ then has the same block structure as $V$, 
so $\Tr[\Gamma_t(V)\delta V]=0$ for every $\delta V$ that only contains correlations between the two groups. 
Moreover, $\gamma$ also vanishes for large bandwidths, as $\Gamma_t(V)\to0$ for $\bs\omega_t\to0$. 

All the inequalities above were checked numerically on random lossy squeezed states, and Lemma~\ref{lemma:gauge} and Lemma~\ref{lemma:tv cov} against exact probability tables for two modes.
The constants are not optimal. For such states with $M=2,3,4$ and a mixture of Gaussian and uniform frequencies we typically find $\sqrt\gamma\approx 10^{-3}$ and $1/v_-\approx 3$-$6$, so that $r_0\approx10^{-5}$-$10^{-4}$, with variations of more than one order of magnitude from state to state:
the radius guaranteed by Theorem~\ref{thm:tv} is very conservative, as numerically $\sqrt{D_T}\simeq\sqrt{g_{V'}[\delta V]}$ up to $\|\delta V\|_2\approx10^{-2}$.

% [gamma_large.jl with the training frequencies (16, 72, 216h, 216l, 288): gamma = 5.776e-9, 1.389e-11, 1.421e-13, 4.197e-13, 6.804e-15; c_gamma = 2.11e5, 2.51e6, 4.87e7, 1.96e7, 2.37e8;
%  r_0: 5.8e-7, 1.1e-8, 2.4e-10, 6.3e-10, 3.5e-11; T/M^2 = 3.9, 1.9, 1.7, 1.7, 1.2]
For the trained states, with the frequencies used for training, we find $\gamma\approx6\times10^{-9}$, $1.4\times10^{-11}$, $1.4\times10^{-13}$, $4\times10^{-13}$ and $7\times10^{-15}$ 
for the 16, 72, 216h, 216l and 288 datasets, respectively, so that the constant in Eq.~\eqref{eq:tv mmd} is $c_\gamma\approx2\times10^5$, $2.5\times10^6$, $5\times10^7$, $2\times10^7$ and $2.4\times10^8$, 
while the radius $r_0$ decreases from $6\times10^{-7}$ to $4\times10^{-11}$: 
Theorem~\ref{thm:tv} shows that the estimation is locally stable, but it is not a certificate for the present data.  
As a function of the bandwidth, $\gamma$ is maximal for $\lambda^2\approx\Var(\hat N)/2$, where it is about twice as large as for $\lambda^2=\Var(\hat N)$, and it decreases rapidly on both sides: 
for the marginal of the trained 216-mode state at high brightness on its first 32 modes, with $T=4096$, we find $\gamma\approx5\times10^{-13}$, $10^{-10}$, $7\times10^{-11}$ and $6\times10^{-14}$ 
for $\lambda^2/\Var(\hat N)=1/16$, $1/2$, $1$ and $16$, respectively, and $\gamma\approx10^{-19}$ for uniform frequencies. 
% [T/M^2: tscan.jl on the 72-mode state and on the 48-mode marginals of 216h and 288, fresh frequencies: gamma(T)/gamma(2M^2) = 0.13-0.14, 0.5, 0.70-0.74, 1, 1.5 for T/M^2 = 1.2, 1.5, 1.7, 2, 3]
Moreover, $\gamma$ depends on the number of frequencies: it vanishes for $T<M^2$ and it is strongly suppressed close to this threshold. 
For the 72-mode state, and for the marginals of the larger ones on 48 modes, $\gamma$ is about $7$ times smaller for $T=1.2M^2$ than for $T=2M^2$, and $1.5$ times larger for $T=3M^2$, 
while $T/M^2$ decreases from $3.9$ for the smallest dataset to $1.2$ for the largest one (Table~\ref{tab:numerics}). 

% [chain example and circuits of fixed depth: chain_corr.jl and local_bound.jl (16 Dec). For the chain g_V on the end-to-end direction is below the bound for b = 0.1, 0.2 and M = 3,...,8.
%  Brick-wall circuits of nearest-neighbour beam splitters on squeezed states with r in [0.5, 1] and transmission 0.6, T = 6 M^2, lambda^2 = Var N, three instances per size:
%  gamma from 1e-7 (M = 4) to 1e-22 (M = 16) for depth 2, and from 5e-7 to 1e-12 for depth 4; with Haar-random interferometers from 1e-6 to 3e-8]
As for the dependence on the size of the system, $\gamma$ can be exponentially small in the number of modes for every choice of the frequencies.
Indeed, for any two modes $i\neq j$ there are unit matrices $\delta V\perp\tang(V)$ that only contain correlations between them,
as the orthogonality to $\tang(V)$ imposes two linear conditions on the four entries of the corresponding block.
For such matrices $|\Tr[\Gamma_t(V)\delta V]|\leq|\chi_V(\bs\omega_t)|\,\|[K_t]_{ij}\|_2/\sqrt2$ by the Cauchy--Schwarz inequality,
where $[K_t]_{ij}$ is the $2\times2$ block between the quadratures of the two modes of the symmetric matrix $K_t=(V+iC_t)^{-1}$, defined as in the proof of Lemma~\ref{lemma:mmd cov}, and therefore
\begin{equation}
  \gamma(V)\leq\min_{i\neq j}\,\frac1{2T}\sum_{t=1}^T|\chi_V(\bs\omega_t)|^2\,\|[K_t]_{ij}\|_2^2.
  \label{eq:gamma pair}
\end{equation}
When the correlations of the state decay with the distance between the modes, so do these blocks.
As an example, let $V=(\openone+bA)\oplus\openone$ in the ordering $(x_1,\dots,x_M,p_1,\dots,p_M)$, where $A$ is the adjacency matrix of a chain of $M$ modes and $0<b<1/4$:
its eigenvalues lie in $[\frac12,\frac32]$ and its symplectic eigenvalues are larger than $1/\sqrt2$ for every $M$.
The only non-zero entry of $[K_t]_{1M}$ is that of $(D_t+bA)^{-1}=\sum_{n\geq0}(-bD_t^{-1}A)^nD_t^{-1}$, where $D_t$ is the diagonal matrix with entries $1+\frac i2\cot(\omega_{t,j}/2)$.
The series converges because $\|D_t^{-1}\|_\infty\leq1$ and $\|A\|_\infty\leq2$, and its terms with $n<M-1$ do not connect the two ends of the chain,
so $\|[K_t]_{1M}\|_2\leq\sum_{n\geq M-1}(2b)^n=(2b)^{M-1}/(1-2b)$ and, by Eq.~\eqref{eq:gamma pair} with $|\chi_V|\leq1$, $\gamma(V)\leq(2b)^{2(M-1)}/[2(1-2b)^2]$.
Numerically we find a similar exponential decay for the states generated by one-dimensional circuits of fixed depth.
The constant in Eq.~\eqref{eq:tv mmd} can thus grow exponentially with the number of modes for states with short-range correlations.
This is a limitation of the proof, which goes through the covariance matrix and therefore requires all its entries to be learnt,
including the correlations between distant modes that barely affect the photon-number distribution,
and it does not imply that the ratio between the TV and the MMD is equally large.

In the trained states the correlations between two modes decay with their separation over about $80$--$90$ modes, as light can circulate several times in the longest loop,
so the pulse trains considered here are at most about three times longer than the range of the correlations.
The values of $c_\gamma$ for the five datasets refer to different states and ratios $T/M^2$,
and they do not discriminate between a power law, with an exponent close to $2$, and an exponential growth at a rate of about $2\%$ per mode.
For the marginals of the trained 216- and 288-mode states on their first $m$ modes, with $T=2m^2$ and $\lambda^2$ equal to the variance of the number of photons in those modes,
the constant in Eq.~\eqref{eq:tv mmd} grows from $2$--$3\times10^5$ for $m=8$ to $1$--$2\times10^6$ for $m=48$ and to $4$--$7\times10^6$ for $m=96$:
the exponent of the corresponding power law increases from about $1$ for the smallest sizes to $2.1$--$2.3$ between $m=72$ and $m=96$.
For larger marginals we evaluated the lower bound $c_\gamma\geq2c_F/\sqrt{\gamma_{\rm pair}}$, where $\gamma_{\rm pair}\geq\gamma$ is the minimum over the pairs of modes of $g_V[\delta V]/\|\delta V\|_2^2$,
with $\delta V$ the component orthogonal to $\tang(V)$ of a perturbation of the correlations between the two modes, as in Eq.~\eqref{eq:gamma pair}.
This lower bound is between $0.4$ and $0.65$ times $c_\gamma$ for all the marginals with $24\leq m\leq96$ and for the full states with up to 216 modes, and $0.15$ times $c_\gamma$ for the 288-mode state, where $T/M^2$ is closest to the threshold.
Between $m=48$ and the full states it grows as $m^{\alpha}$ with $\alpha$ between $1.8$ and $2.2$, and an additional exponential factor in the fit has a rate of at most $0.5\%$ per mode.
Above about $50$ modes the growth is thus compatible with a power law,
whereas for uniform frequencies $\gamma$ is approximately proportional to the collision probability and decreases much faster with the number of modes.
A slow exponential growth cannot be excluded, in particular for pulse trains much longer than the range of the correlations,
and establishing the scaling of the constant, as well as how closely it reflects the actual relation between the TV and the MMD, requires further studies.

% [the numbers of this paragraph are from export_marginals.jl + tv_constants.py]
The constant of Theorem~\ref{thm:tv} is also very conservative. For the marginals of the trained states on two and three modes we computed the photon-number distribution numerically, 
from the discrete Fourier transform of the characteristic function on a grid that is fine enough for the truncation of the photon numbers to be negligible, 
and hence the ratio between $\TV(p,q)$ and $\sqrt{D_T(\rho,\sigma)}$ to first order in $\delta V$, for $T\to\infty$. 
For three modes and the bandwidth used for the full state, the maximum of this ratio over the directions orthogonal to $\tang(V)$ lies between the value found by a numerical search 
and an upper bound that follows from the classical Fisher information of the marginal: it is between $40$ and $1.2\times10^2$ for the 16-mode dataset, 
between $3\times10^2$ and $10^3$ for the 72-mode one, and between $10^3$ and $2.5\times10^4$ for the larger ones, 
while Theorem~\ref{thm:tv} applied to the same marginals gives constants that are about four orders of magnitude larger. 
This is mostly due to Lemma~\ref{lemma:tv cov}, which bounds the distance between the distributions with that between the quantum states, as the latter also differ along directions that barely affect the photon-number statistics. 
For large bandwidths the numerical results are consistent with a maximum that grows as $\lambda^4$, whereas for a random direction $\delta V$ the ratio is between 2 and 6 for all the datasets:
a wide kernel is sensitive to generic errors, but weakly constrains a few directions that only affect high-order correlations.
A local bound in terms of the classical Fisher information of the photon-number distribution, to which the directions that barely affect the statistics do not contribute,
may therefore have a more favourable scaling than Theorem~\ref{thm:tv}, and is left for future work.

\section{Expectation values}%
\label{app:moments}

The MMD is an integral probability metric \cite{gretton2012kernel}: for any function $h$ in the reproducing kernel Hilbert space 
$\langle h\rangle_p=\ave_{\bs n\sim p}h(\bs n)=\langle h,\mu_p\rangle$, and hence $|\langle h\rangle_p-\langle h\rangle_q|\leq\|h\|\,\mathrm{MMD}(p,q)$, with equality for $h\propto\mu_p-\mu_q$. 
A small MMD thus guarantees that all the observables with a bounded norm have close expectation values, in analogy with shadow tomography \cite{aaronson2018shadow,huang2020predicting}. 
Since $|h(\bs n)|=|\langle h,K(\cdot,\bs n)\rangle|\leq\|h\|$, all these observables are bounded, while photon-number correlators such as $n_in_j$ are not: their norm is infinite. 
Indeed, moving a probability $\epsilon$ to an outcome with arbitrarily many photons changes the MMD by at most $2\epsilon$ and the correlators by an arbitrarily large amount. 
For the Gaussian kernel the simplest remedy is a Gaussian window. We consider the observables 
\begin{equation}
  O_{i_1\cdots i_k}(\bs n)=(n_{i_1}-c_{i_1})\cdots(n_{i_k}-c_{i_k})\,w_{\bs c}(\bs n),\qquad w_{\bs c}(\bs n)=e^{-\|\bs n-\bs c\|^2/\lambda^2},
  \label{eq:windowed correlators}
\end{equation}
with $O=w_{\bs c}$ for $k=0$, where $\bs c\in\mathbb R^M$ is arbitrary: for $\bs c=0$ they are the windowed correlators of the main text, 
while for $\bs c$ equal to the mean photon numbers their averages are windowed versions of the central moments 
$\langle(n_{i_1}-\langle n_{i_1}\rangle)\cdots(n_{i_k}-\langle n_{i_k}\rangle)\rangle$, which coincide with the connected correlators for $k=2$ and $k=3$.

\begin{lemma}\label{lemma:moments}
  Let $K(\bs n-\bs m)=e^{-\|\bs n-\bs m\|^2/\lambda^2}$, let $p$ and $q$ be two probability distributions on $\mathbb N^M$, not necessarily produced by Gaussian states, let $\bs c\in\mathbb R^M$, 
  and let $\Delta_{i_1\cdots i_k}=\langle O_{i_1\cdots i_k}\rangle_p-\langle O_{i_1\cdots i_k}\rangle_q$, with $O_{i_1\cdots i_k}$ as in Eq.~\eqref{eq:windowed correlators}. Then 
  \begin{equation}
    \mmdm(p,q)=\sum_{k=0}^\infty\frac{(2/\lambda^2)^k}{k!}\sum_{i_1,\dots,i_k=1}^M\Delta_{i_1\cdots i_k}^2 .
    \label{eq:mmd moments}
  \end{equation}
  Hence, for every $k\geq0$,
  \begin{equation}
    \sum_{i_1,\dots,i_k=1}^M\Delta_{i_1\cdots i_k}^2\leq k!\left(\frac{\lambda^2}2\right)^k\mmdm(p,q),
    \label{eq:moments bound}
  \end{equation}
  and $|\Delta_{i_1\cdots i_k}|\leq\sqrt{\alpha!}\,(\lambda^2/2)^{k/2}\,\mathrm{MMD}(p,q)$, where $\alpha!=\prod_j\alpha_j!$ and $\alpha_j$ is the number of times that mode $j$ appears in $i_1,\dots,i_k$; 
  in particular $\alpha!=1$ if the modes are all different, and $\alpha!\leq k!$ in general.
\end{lemma}
\begin{proof}
  Let $\bs x=\bs n-\bs c$ and $\bs y=\bs m-\bs c$. Since $\|\bs n-\bs m\|^2=\|\bs x\|^2+\|\bs y\|^2-2\,\bs x\cdot\bs y$, the Taylor series of $e^{2\bs x\cdot\bs y/\lambda^2}$ gives 
  \begin{equation}
    K(\bs n-\bs m)=w_{\bs c}(\bs n)\,w_{\bs c}(\bs m)\sum_{k=0}^\infty\frac{(2/\lambda^2)^k}{k!}(\bs x\cdot\bs y)^k
    =\sum_{k=0}^\infty\frac{(2/\lambda^2)^k}{k!}\sum_{i_1,\dots,i_k=1}^M O_{i_1\cdots i_k}(\bs n)\,O_{i_1\cdots i_k}(\bs m),
  \end{equation}
  where we have expanded $(\bs x\cdot\bs y)^k=\sum_{i_1,\dots,i_k}(x_{i_1}y_{i_1})\cdots(x_{i_k}y_{i_k})$. 
  We insert this expansion in $\mmdm(p,q)=\sum_{\bs n,\bs m}[p(\bs n)-q(\bs n)][p(\bs m)-q(\bs m)]K(\bs n-\bs m)$: for each term the sums over $\bs n$ and $\bs m$ factorize 
  and each of them is equal to $\Delta_{i_1\cdots i_k}$, which gives Eq.~\eqref{eq:mmd moments}. 
  The order of the sums can be exchanged because the series converges absolutely, as 
  $w_{\bs c}(\bs n)w_{\bs c}(\bs m)\sum_k(2/\lambda^2)^k(\sum_i|x_iy_i|)^k/k!=e^{-\sum_i(|x_i|-|y_i|)^2/\lambda^2}\leq1$. 
  All the terms in Eq.~\eqref{eq:mmd moments} are non-negative, so each order $k$ is at most $\mmdm(p,q)$, which is Eq.~\eqref{eq:moments bound}. 
  Finally, the $k!/\alpha!$ distinct orderings of $i_1,\dots,i_k$ give the same $\Delta_{i_1\cdots i_k}$, so the left-hand side of Eq.~\eqref{eq:moments bound} contains $\Delta_{i_1\cdots i_k}^2$ exactly $k!/\alpha!$ times, 
  which gives the bound on a single correlator. 
\end{proof}

Dividing Eq.~\eqref{eq:moments bound} by the number $M^k$ of correlators of order $k$, their root-mean-square error is at most $\sqrt{k!}\,(\lambda^2/2M)^{k/2}$ times the MMD. 
For the bandwidths of our frequencies (Appendix~\ref{app:Numerics}) $\lambda^2/2M\leq0.70$, which for $\bs c=0$ gives the values quoted in the main text: $0.84$ for the windowed mean photon numbers ($k=1$) and $0.99$ for the pair correlators ($k=2$). 
The expansion of the kernel in the proof is the explicit feature map of the reproducing kernel Hilbert space of the Gaussian kernel \cite{steinwart2006explicit}, 
and Eq.~\eqref{eq:mmd moments} is the counterpart for photon numbers of the decomposition of the \mmd of qubit distributions into correlators of Pauli operators \cite{rudolph2024trainability}: 
the \mmd is a weighted sum of the squared errors on all the windowed correlators, with weights $(2/\lambda^2)^k/k!$ that decrease with the order whenever $\lambda^2\geq2$. 
When $\lambda^2=\Var(\hat N)$ is of the order of $M$, as in the datasets of Table~\ref{tab:numerics}, the mean squared error on the correlators of a given order is thus at most of the order of $\mmdm(p,q)$, irrespective of $M$, 
although a single correlator of $k$ different modes can deviate by up to $(\lambda^2/2)^{k/2}$ times the MMD. 

The window has a simple origin in terms of the characteristic function. 
Since, for distributions with finite moments, $\langle(n_{i_1}-c_{i_1})\cdots(n_{i_k}-c_{i_k})\rangle$ is obtained by applying $(-i\partial_{\omega_{i_1}})\cdots(-i\partial_{\omega_{i_k}})$ to $\chi(\bs\omega)e^{-i\bs\omega\cdot\bs c}$ at $\bs\omega=0$, 
and $\ave_{\bs\omega}e^{i\bs\omega\cdot(\bs n-\bs c)}=w_{\bs c}(\bs n)$ for Gaussian frequencies with variance $2/\lambda^2$, 
the windowed correlator $\langle O_{i_1\cdots i_k}\rangle$ is the same derivative averaged over the frequencies instead of evaluated at $\bs\omega=0$: 
the \mmd probes the characteristic function at frequencies of order $1/\lambda$ rather than at the origin. 
The window is of order one where the distribution is concentrated: by Jensen's inequality $\langle w_{\bs c}\rangle_q\geq e^{-\sum_i\langle(n_i-c_i)^2\rangle_q/\lambda^2}$. 
If $\bs c$ is the vector of the mean photon numbers of $q$ this gives $\langle w_{\bs c}\rangle_q\geq e^{-\sum_i\Var(\hat n_i)/\lambda^2}$, 
which is at least $e^{-1}$ for $\lambda^2=\Var(\hat N)$ when $q$ is the distribution of a Gaussian state with no displacement, as its photon-number covariances \eqref{eq:photon cov} are non-negative. 
% [Monte Carlo over Gaussian frequencies with the bandwidths of the training frequencies: <w_0> = 0.505, 0.448, 0.418, 0.462, 0.424 and <w_c> = 0.556, 0.516, 0.527, 0.490, 0.524 for 16, 72, 216h, 216l, 288]
For the trained states and the bandwidths used here we find $\langle w_{\bs 0}\rangle$ between $0.42$ and $0.51$, and $\langle w_{\bs c}\rangle$ between $0.49$ and $0.56$ for $\bs c$ equal to the mean photon numbers. 

Together with Theorem~\ref{thm:error}, Eq.~\eqref{eq:moments bound} certifies the windowed correlators of the trained state from the test cost: 
with probability at least $1-2\delta$ the left-hand side of Eq.~\eqref{eq:moments bound}, with $p$ and $q$ the distributions of the trained state and of the experiment, 
is at most $k!(\lambda^2/2)^k$ times the right-hand side of Eq.~\eqref{eq:S T bound}, for every $\bs c$ at the same time. 
As discussed after Theorem~\ref{thm:error}, this certificate is limited by the $1/T$ term: for $\delta=0.025$ the right-hand side of Eq.~\eqref{eq:S T bound} 
corresponds to an MMD of at most $0.021$ for the three largest datasets, $0.055$ for 72 modes and $0.172$ for 16 modes,
up to the dependence of the bandwidth on the samples discussed in Appendix~\ref{app:Numerics}.
The values quoted in the main text are instead estimates: the square roots of the test costs of Table~\ref{tab:numerics} are about $10^{-3}$ for the trained states and $2\times10^{-2}$ for the Borealis model.

The same bounds apply when the learnt state is used to reproduce the experiment with a second device. 
Let $q$ be the distribution of the experiment, $p$ that of the learnt state and $p'$ that of a device that implements it. 
The MMD is the norm of the difference between the mean embeddings and thus satisfies the triangle inequality, $\mathrm{MMD}(p',q)\leq\mathrm{MMD}(p',p)+\mathrm{MMD}(p,q)$: 
Eq.~\eqref{eq:moments bound} then holds for the windowed correlators of the two experiments with $\mmdm(p',q)\leq[\mathrm{MMD}(p',p)+\mathrm{MMD}(p,q)]^2$ on the right-hand side, 
where $\mathrm{MMD}(p,q)$ is the learning error and $\mathrm{MMD}(p',p)$ is the error with which the second device implements the learnt state. 
As a term of comparison for the latter, the square roots of the test costs of Table~\ref{tab:numerics} are between 16 and 23 times larger for the Borealis model than for the trained states. 

% [the numbers of this paragraph are from moment_constants.jl with freshly drawn frequencies: rerun it with the frequencies used for training before keeping them]
For Gaussian states the correlators without the window are functions of the covariance matrix, and to first order in $\delta V=V_\rho-V_\sigma$ 
their errors are linear in $\delta V$ and can be compared with $\sqrt{D_T(\rho,\sigma)}\simeq\sqrt{g_V[\delta V]}$, where $g_V$ is the quadratic form of Eq.~\eqref{eq:gamma}. 
For the trained 16- and 72-mode states, with frequencies sampled as in Appendix~\ref{app:Numerics}, the maximum over $\delta V\perp\tang(V)$ of the ratio between 
the Euclidean norm of the errors on the $M$ mean photon numbers and $\sqrt{g_V[\delta V]}$ is $16$ and $38$, respectively, 
and that for the Frobenius norm of the errors on the photon-number covariance matrix \eqref{eq:photon cov} is $62$ and $1.8\times10^2$, 
namely between $2.5$ and $4.5$ per mode or per pair of modes in root mean square. For uniformly distributed frequencies the same ratios for 16 modes are $7\times10^2$ and $1.6\times10^3$.

\end{document}